\documentclass[12pt]{article}
\usepackage{a4wide,amssymb,cite}
\pdfoutput=1

\usepackage{a4wide,amssymb,graphicx}
\usepackage{epsfig}
\usepackage[usenames,dvipsnames]{color}
\usepackage{slashed}
\usepackage{amssymb,cite,graphicx}
\usepackage{slashed}
\usepackage{amsmath,bm,bbm}
\usepackage{amsfonts}
\usepackage[titletoc,title]{appendix}
\usepackage[small]{caption}
\usepackage[margin=1in]{geometry}
\usepackage[multiple]{footmisc}
\usepackage{mathtools}
\usepackage{slashed}
\usepackage[nottoc]{tocbibind}
\usepackage{xcolor}

\newcommand{\be}{\begin{equation}}
\newcommand{\ee}{\end{equation}}
\newcommand{\bea}{\begin{eqnarray}}
\newcommand{\eea}{\end{eqnarray}}

\def\circa#1{\,\raise.3ex\hbox{$#1$\kern-.75em\lower1ex\hbox{$\sim$}}\,}

\begin{document}

\begin{titlepage}
%
%


%

\begin{centering}
\vspace{1cm}
{\Large {\bf Resonant non-abelian vector dark matter \vspace{0.3cm} \\ and indirect detection}} \\

\vspace{1.5cm}

\begin{centering}
{\bf  Hyun Min Lee$^{1,2,\dagger}$ and Sanghun Lee$^{1,\sharp}$}
\end{centering}
\\
\vspace{.5cm}

{\it $^1$Department of Physics, Chung-Ang University, Seoul 06974, Korea.} \\
\vspace{.2cm}
{\it $^2$School of Physics, Korea Institute for Advanced Study, Seoul 02455, Korea.}

\vspace{.5cm}


\end{centering}
\vspace{2cm}

\begin{abstract}
\noindent
We present the $SU(2)_X\times U(1)_{Z'}$ models for vector dark matter where the resonant mass condition is obtained from the VEV of a quintuplet Higgs scalar of $SU(2)_X$. 
We regard $U(1)_{Z'}$ as the dark $U(1)_{Z'}$ with a gauge kinetic mixing or new anomaly-free gauge symmetries beyond the SM such as  $U(1)_{B-L}$  or $U(1)_{L_\mu-L_\tau}$.  
We show that the $s$-channel resonance condition for dark matter can be maintained for a small dark Weinberg angle between dark isospin-neutral gauge bosons. Taking into account both the direct detection bounds and the correct relic density for dark matter, we show that  the DM annihilation channels into the visible sector are suppressed by the combination of the $p$-wave suppression and a small dark Weinberg angle at freeze-out, but they can be enhanced by the efficient resonance phenomena in Milky Way(MW), exceeding the thermal cross section by the order of magnitude. In particular, we find that the $p$-wave DM annihilations into $WW$  in the dark $U(1)_{Z'}$ case or $\tau{\bar\tau}$ in the $U(1)_{L_\mu-L_\tau}$ model can be enhanced on-resonance to account for the gamma-ray excesses observed in the MW halo while satisfying the bounds from Fermi-LAT dwarf galaxies. It would be worthwhile to study the detailed DM phenomenology for cosmic gamma-ray and neutrino searches including the other annihilation channels in each of the models.

\end{abstract}

\vspace{2.5cm}

\begin{flushleft} 
$^\dagger$Email: hminlee@cau.ac.kr \\
$^\sharp$Email: sanghunlee218@gmail.com
\end{flushleft}

\end{titlepage}

\section{Introduction}

Dark matter is ubiquitous from local galaxies, large scale structure to Cosmic Microwave Background anisotropies in the early Universe. However, we don't have a convincing evidence for the non-gravitational interactions of dark matter and it is even unclear how and when the abundance of dark matter is determined.

There have been a lot of efforts in the direct detection experiments for dark matter such as Xenon-nT \cite{xenonnt}, PandaX-4T \cite{pandax}, LZ \cite{LZ}, etc, but with null results.
Thus, the direct interactions of dark matter to the Standard Model (SM) turns out to be suppressed. 
However, dark matter has been in the thermal environment of chemical equilibrium during freeze-out and virial equilibrium in galaxies, etc.  Thus, it is important to identify the velocity dependence of dark matter interactions and take a proper average over the DM velocities \cite{velocityaverage}. In particular, it is demanding to take a proper care of DM annihilation \cite{resonance,hitoshi,average} or scattering \cite{s-scattering,u-scattering} in the presence of the resonances in the dark sector and get the correct results of enhanced cross sections.

In this article, we revisit models for vector dark matter from a $SU(2)_X$ gauge symmetry, augmented by an extra  $U(1)_{Z'}$ gauge symmetry \cite{VDM,VDM1}. After the dark gauge symmetries are broken spontaneously, the dark isospin-neutral gauge boson ($X_3$) mixes with the $Z'$ gauge boson of the $U(1)_{Z'}$, via the generalized dark Weinberg angle, thus it communicates the dark isospin-charged vector dark matter ($X_\pm$) to the SM through the $Z'$-portal interactions. In this model, the dark gauge bosons belonging to $SU(2)_X$ satisfy specific mass relations depending on the $SU(2)_X$ representation of the dark Higgs. In particular, we   attribute the $s$-channel resonance condition, $m_{X_3}=2m_{X_\pm}$, to the quintuplet dark Higgs, and maintain the mass relation approximately for a small dark Weinberg angle.

Regarding the $U(1)_{Z'}$ as being the dark gauge symmetry with a gauge kinetic mixing or  some examples of anomaly-free gauge symmetries without extra fermions such as $U(1)_{B-L}$ or $U(1)_{L_\mu-L_\tau}$ with a negligible gauge kinetic mixing, we determine the DM relic density from the thermal freeze-out and compare the averaged DM annihilations during freeze-out to those in Milky Way(MW).  In this procedure, we take care of the resonance poles at the mixture of $X_3$ and $Z'$ for thermal average at both freeze-out and MW, and impose the constraints from direct detection and correct relic density on the parameters of the model at the same time.
The DM annihilation channels depend on the types of the $U(1)_{Z'}$ interactions and the extra scalars in the dark sector.
Thus, focusing on either the dark $U(1)_{Z'}$ or $U(1)_{L_\mu-L_\tau}$ models, we investigate the possibility of explaining the recent gamma-ray excesses obtained in the MW halo \cite{haloexcess}, in terms of  the dark matter annihilations into $W^+W^-$ or $\tau{\bar\tau}$, which are enhanced through the $s$-channel resonances in MW \cite{MW-s}. 
A similar $SU(2)_X$ model with the quintuplet Higgs was considered in Ref.~\cite{resDM}, but only the $U(1)_{B-L}$ was taken as the extra $U(1)$ gauge symmetry and there was no study on implications of the resonant condition for indirect detection.

The paper is organized as follows.
We begin with the description of the new matter content and interactions for our work. 
Then, we present the mass spectrum and mixings in the dark gauge and Higgs sectors and compute the decay widths for the mediator gauge bosons. Next we consider the DM annihilation cross sections in the models and obtain the DM relic density by solving the Boltzmann equations during freeze-out.  We continue to discuss the constraints coming from direct detection in the benchmark scenarios with a large or small dark Weinberg angle, and identify the implications of the DM annihilations for the halo excesses in MW.
Finally, conclusions are drawn.  
There are two appendices dealing with the mixings between the neutral gauge bosons and their interactions in the models and the details of the gauge interactions for the quintuplet Higgs.

\section{Setup}

We consider models for dark matter with a local $SU(2)_X\times U(1)_{Z'}$ symmetry in the dark sector.
The dark Higgs sector is composed of a singlet scalar $S$ and a nontrivial representation scalar $H_X$ under $SU(2)_X$, and their $U(1)_{Z'}$ charges are given by $Z'=q_S$ and $q_{H_X}$, respectively. Without loss of generality, we choose $q_{H_X}=I$ where $I$ is the dark isospin of $H_X$. 
For a singlet $S$, a doublet $\Phi$,  a triplet $T$, a quadruplet $Q_4$, a quintuplet $Q_5$, etc,  with $I=\frac{1}{2}, 1, \frac{3}{2}, 2$, etc,  respectively, we assign $Z'=q_S$ and $Z'=I=\frac{1}{2},1, \frac{3}{2}, 2$, etc,  resulting in $I(I+1)-(I_3)^2=I=\frac{1}{2}, 1, \frac{3}{2}, 2$, etc.  For the dark $U(1)_{Z'}$, we assume that the SM particles are neutral under $U(1)_{Z'}$.
In this case, the $Z'$ gauge boson couples to the SM via the gauge kinetic mixing (Model I).

Alternatively to the dark $U(1)_{Z'}$, we can consider anomaly-free gauge symmetries, such as $L_i-L_j$ with $i\neq j$ or $B-L$ with three right-handed neutrinos. Thus, we also compare the cases with $B-L$ (Model II) or  $L_\mu-L_\tau$ (Model III)  for  the DM phenomenology.

The Lagrangian for the dark sector in our model is then given by
\be
{\cal L}= -\frac{1}{4} {\vec X}_{\mu\nu}\cdot {\vec X}^{\mu\nu}-\frac{1}{4} Z'_{\mu\nu} Z^{\prime \mu\nu}+ \mathcal{L}_{\rm scalar}+{\cal L}_{Z'-{\rm portal}}+ {\cal L}_{H-{\rm portal}}\, \label{dLag}
\ee
where the field strength tensors are ${\vec X}_{\mu\nu}=\partial_\mu {\vec X}_\nu-\partial_\nu {\vec X}_\mu+g_X ({\vec X}_\mu\times {\vec X}_\nu) $ and $Z'_{\mu\nu}=\partial_\mu Z'_\nu -\partial_\nu Z'_\mu$. The scalar part of the Lagrangian containing the SM Higgs doublet $H$ is given by
\bea\label{eq:Vhiggs}
\mathcal{L}_{\rm scalar}&=&  |D_\mu S|^2 +m^2_S |S|^2 -\lambda_S |S|^4 + |D_\mu H_X|^2  \nonumber \\
&&+m^2_{H_X} |H_X|^2 -\lambda_{H_X} |H_X|^4+{\tilde\lambda}_{H_X} (H_X^\dagger t_i H_X)(H_X^\dagger t_i H_X)+ V_{\rm mix}(S,H_X)  \nonumber \\
&&+|D_\mu H|^2+m^2_H |H|^2 -\lambda_H |H|^4
\eea
where the covariant derivatives for $S$ and $H_X$ are 
\be
D_\mu=\partial_\mu-i g_X {\vec t}\cdot {\vec X}_\mu-i g_{Z'} Z' Z'_\mu
\ee
with $t_i (i=1,2,3)$ being $SU(2)_X$ generators satisfying $[t_i,t_j]=i\epsilon_{ijk}t_k$, $ V_{\rm mix}$ being  the scalar potential including mixing quartic couplings between dark Higgs fields\footnote{ Notice that we can set ${\tilde \lambda}_{H_X}=0$ when $H_X$ is a doublet.}, and $q_{Z'}=q_S$ or $q_{H_X}$. 
We can also introduce a gauge kinetic mixing between $Z'$ and hypercharge gauge bosons,
\bea
{\cal L}_{Z'{\rm- portal}} = -\frac{1}{2} \,\sin\xi\, Z'_{\mu\nu} B^{\mu\nu}.  \label{kinmix}
\eea
The above kinetic mixing will play the role of the portal between the dark sector and the Standard Model in the dark $U(1)_{Z'}$ case. 
For completeness, we allow for Higgs portal couplings between the dark scalars and the SM Higgs,
\bea
{\cal L}_{H{\rm- portal}} =  -\lambda_{S H} |S|^2 |H|^2-\lambda_{H_X H}|H_X|^2|H|^2-\lambda_{H_X S}|H_X|^2 |S|^2.  \label{Higgsp}
\eea
For instance, we denote $\lambda_{H_X H}=\lambda_{Q_5 H}$ and $\lambda_{H_X S}=\lambda_{Q_5 S}$ for the quintuplet Higgs.

Moreover, expanding eq.~(\ref{dLag}), we enumerate  the relevant self-interacting interactions of $SU(2)_X$ dark gauge bosons for the DM annihilations,
\bea
{\cal L}_{X,{\rm self}} &=&-\frac{1}{2}g_X (\partial_\mu {\vec X}_\nu -\partial_\nu {\vec X}_\mu)\cdot ({\vec X}^\mu\times {\vec X}^\nu) -\frac{1}{4} g^2_X ({\vec X}_\mu\cdot {\vec X}^\mu)^2 \nonumber \\
&&+\frac{1}{4}g^2_X({\vec X}_\nu\cdot {\vec X}^\mu)({\vec X}_\mu\cdot {\vec X}^\nu)\, \nonumber \\
&\equiv &{\cal L}_3 +{\cal L}_4 \label{self}
\eea
with 
\bea
{\cal L}_3 &=&-i g_X\bigg[
\left(\partial^\mu X^\nu -\partial^\nu X^\mu\right)
 X^\dagger_\mu X_{3,\nu} -
\left(\partial^\mu X^{\nu\dagger} -\partial^\nu X^{\mu\dagger}\right)
 X_\mu X_{3,\nu} \nonumber \\
&& + X_\mu X^\dagger_\nu\left(\partial^\mu X^\nu_3 -\partial^\nu X^\mu_3\right)
\bigg],
 \nonumber \\
{\cal L}_4&=& -{g^2_X\over 2}\left[
\left(X^\dagger_\mu X^\mu\right)^2 - X^\dagger_\mu X^{\mu\dagger}
X_\nu X^\nu \right]
- g^2_X\,\left(
X_\mu^\dagger X^\mu X_{\nu,3} X^\nu_3 - X^\dagger_\mu X^\mu_3 X_\nu X^\nu_3
\right)
\eea
where $X_\mu= (X_{1,\mu}+i X_{2,\mu})/\sqrt{2}\equiv X_-$ and its complex conjugate, $X^\dagger_\mu= (X_{1,\mu}-i X_{2,\mu})/\sqrt{2}\equiv X_+$.

\section{Dark spectroscopy and interactions}

We continue to work out the mass spectrum/mixing and the dark gauge interactions in the dark gauge sector and the decay widths for the mediator gauge bosons. We also discuss the mass spectrum/mixing and the gauge interactions for the $SU(2)_X$ representation scalar, focusing on the quintuplet Higgs.

\subsection{Gauge boson masses}

In the presence of dark Higgs fields $F=S$ or $H_X$  in the representation with $SU(2)_X$ isospin $I$, general dark gauge boson mass terms are given by
\bea
{\cal L}_{X,X_3,Z',{\rm masses}} 
&=&F^\dagger \Big(g^2_X[I(I+1)-(I_3)^2]X^\dagger_\mu X^\mu+g^2_X (I_3)^2 X_{3\mu} X^\mu_3  \nonumber \\
&&\quad+g^2_{Z'} q_{F}^2 Z'_\mu Z^{\prime \mu}+2 g_X g_{Z'}  (q_{F} I_3)   Z'_\mu X^\mu_3  \Big) F, \label{su2gauge}
\eea
with $q_{F}=q_S$ for $S$ and $q_F=I$ for $H_X=\Phi, T, Q_4, Q_5$.
We can identify the dark charge $Q_X$ by $Q_X=I_3+q_F$, so the dark-neutral component of $H_X$  corresponds to $I_3=Q_X-q_{H_X}=-q_{H_X}=-I$. Furthermore, the VEV of the singlet scalar $S$ breaks the remaining $U(1)_{Q_X}$ spontaneously to give the dark photon a nonzero mass. 
Then, taking the VEV of $H_X$ along the dark-neutral component, we obtain the part of the Lagrangian containing the VEVs as
\bea
{\cal L}_{X,X_3,Z',{\rm masses}} &\supset& 
H^\dagger_X \Big(I g^2_XX^\dagger_\mu X^\mu+I^2 g^2_X X_{3\mu} X^\mu_3 +I^2 g^2_{Z'}  Z'_\mu Z^{\prime \mu} \nonumber \\
&&\quad -2I^2 g_X g_{Z'}  Z'_\mu X^\mu_3  \Big) H_X + S^\dagger I^2 g^2_{Z'} Z'_\mu Z^{\prime \mu} S. \label{su2gaugeA}
\eea

Explicitly, we take a  nonzero VEV for the dark Higgs as $\langle S\rangle=\frac{1}{\sqrt{2}}\,v_S$, $\langle\Phi\rangle=\frac{1}{\sqrt{2}}\,(0,v_\Phi)^T$,  $\langle T\rangle=(0, 0,\frac{1}{\sqrt{2}} v_T)^T$, $\langle Q_4\rangle=(0, 0,0,\frac{1}{\sqrt{2}} v_{Q_4})^T$ or $\langle Q_5\rangle=(0, 0,0,0,\frac{1}{\sqrt{2}} v_{Q_5})^T$. Then, the dark-charged gauge bosons, $X_\mu, X^\dagger_\mu$, have masses, 
\be
m^2_X= \frac{1}{2} g^2_X  I v^2_I \label{mass1}
\ee
where $v_I=v_\Phi, v_T, v_{Q_4}, v_{Q_5}$.
On the other hand, the mass matrix for neutral gauge bosons, $Z'_\mu$ and $X_{3\mu}$, takes the following form,
\bea
M^2_{2\times 2}=m^2_{X_3}\left(\begin{array}{cc} \beta s^2_X  & -s_X c_X \\   -s_X c_X  & c^2_X  \end{array} \right) \label{mass22}
\eea
where $m^2_{X_3}\equiv (g^2_X+g^2_{Z'}) I^2 v^2_I$, 
$c_X\equiv \cos\theta_X$ and $s_X\equiv \sin\theta_X$, with $\sin\theta_X=g_{Z'}/\sqrt{g^2_X+g^2_{Z'}}$, and 
\bea
\beta\equiv 1+\frac{q^2_S v^2_S}{I^2 v^2_I }. 
\eea
Then, making a rotation of dark gauge fields to mass eigenstates, ${\tilde Z}'_\mu, {\tilde X}_{3\mu}$,  as
\bea
\left(\begin{array}{c}  Z'_\mu \\ X_{3\mu} \end{array} \right)= \left(\begin{array}{cc} \cos\theta'_X & -\sin\theta'_X \\   \sin\theta'_X & \cos\theta'_X \end{array} \right) \left(\begin{array}{c}  {\tilde Z}'_\mu \\ {\tilde X}_{3\mu} \end{array} \right)
\eea
with
\bea
\tan(2\, \theta'_X)= \frac{2c_X s_X}{c^2_X-\beta\, s^2_X}, \label{gaugemix}
\eea
we obtain the mass eigenvalues for dark gauge bosons,
\bea
m^2_{ {\tilde Z}'} &=&m^2_{X_3}c^2_X  (1-\cot\theta'_X\, \tan\theta_X),  
\label{mass2} \\
m^2_{{\tilde X}_{3}} &=& m^2_{X_3}c^2_X(1+\tan\theta'_X\, \tan\theta_X). \label{mass3}
\eea
Here, $m^2_{X_3}c^2_X =g^2_X I^2 v^2_I$, and we can solve eq.~(\ref{gaugemix}) for $\tan\theta'_X$, in terms of $\tan\theta_X$ and $\beta$, as follows,
\bea
\tan\theta'_X=\frac{1}{2\tan\theta_X} \bigg[-(1-\beta^2\tan^2\theta_X)\pm \sqrt{(1-\beta^2\tan^2\theta_X )^2+4 \tan^2\theta_X} \bigg].
\eea

First, we consider the case with $\beta\gg \cot^2\theta_X$.
Then, from eq.~(\ref{gaugemix}), we get $\tan\theta'_X\approx -\frac{1}{\beta\tan\theta_X}$, leading to the approximate gauge boson masses,
\bea
m^2_{ {\tilde Z}'} &\approx& g^2_X I^2 v^2_I \Big( 1+\beta \tan^2\theta_X\Big)\simeq q^2_S v^2_S g^2_{Z'}, \\
m^2_{{\tilde X}_{3}} &\approx& g^2_X I^2 v^2_I \Big( 1-\frac{1}{\beta}\Big) = 4m^2_X \bigg(\frac{I}{2}\bigg) \Big( 1-\frac{1}{\beta}\Big). \label{genmassdiff}
\eea
Then, ignoring the mass splitting due to the dark Weinberg mixing and keeping only one Higgs representation with $I=\frac{1}{2}, 1, \frac{3}{2}, 2$, we get
\bea
m^2_{{\tilde X}_{3}} &\approx&  m^2_X, \quad 2m^2_X, \quad 3 m^2_X, \quad  4m^2_X.
\eea
In particular, for $I=2$, the masses for $SU(2)_X$ gauge bosons satisfy $m^2_{{\tilde X}_3}\simeq 4m^2_X\big(1-\frac{1}{\beta}\big)$, with $m_X=g_X v_{Q_5}$ from eq.~(\ref{mass1}). In this case, the DM annihilations with ${\tilde X}_3$ in the $s$-channel is always off-resonance and the ${\tilde X}_3\to XX$ decay mode is forbidden kinematically. This is the case when ${\tilde Z}'$ is much heavier than the weak scale due to the collider bounds, such as $U(1)_{B-L}$ (Model II).

On the other hand, taking $|\theta'_X|\simeq |\theta_X|\ll 1$, we get the dark gauge boson masses as
\bea
m^2_{{\tilde Z}'} &\simeq& g^2_X I^2 v^2_I (\beta-1)\tan^2\theta_X \simeq q^2_S v^2_S g^2_{Z'}, \\
m^2_{{\tilde X}_3}&\simeq&  g^2_X  I^2 v^2_I  (1+\tan^2\theta_X) = 4m^2_X  \bigg(\frac{I}{2}\bigg) (1+\tan^2\theta_X). \label{resmass}
\eea
In this case,  for $I=2$, we obtain $m^2_{{\tilde X}_3}\simeq 4m^2_X(1+\tan^2\theta_X)$. Thus,  for satisfying the s-channel resonant condition for the DM annihilation, we need $|\theta'_X|\simeq|\theta_X|\ll 1$ or $g_{Z'}\ll g_X$ and $m_{{\tilde Z}'}\ll m_{{\tilde X}_3}$ for $v_S\sim v_I$ and $g_{Z'}\ll g_X$. This is the case for the dark $U(1)'$ (Model I) or $U(1)_{L_\mu-L_\tau}$ (Model III) for which there is no strong bound on the extra gauge boson of weak scale. For the later discussion on the resonant vector dark matter,  we focus on the case with quintuplet Higgs. 

\begin{figure}[!t]
\begin{center}
 \includegraphics[width=0.40\textwidth,clip]{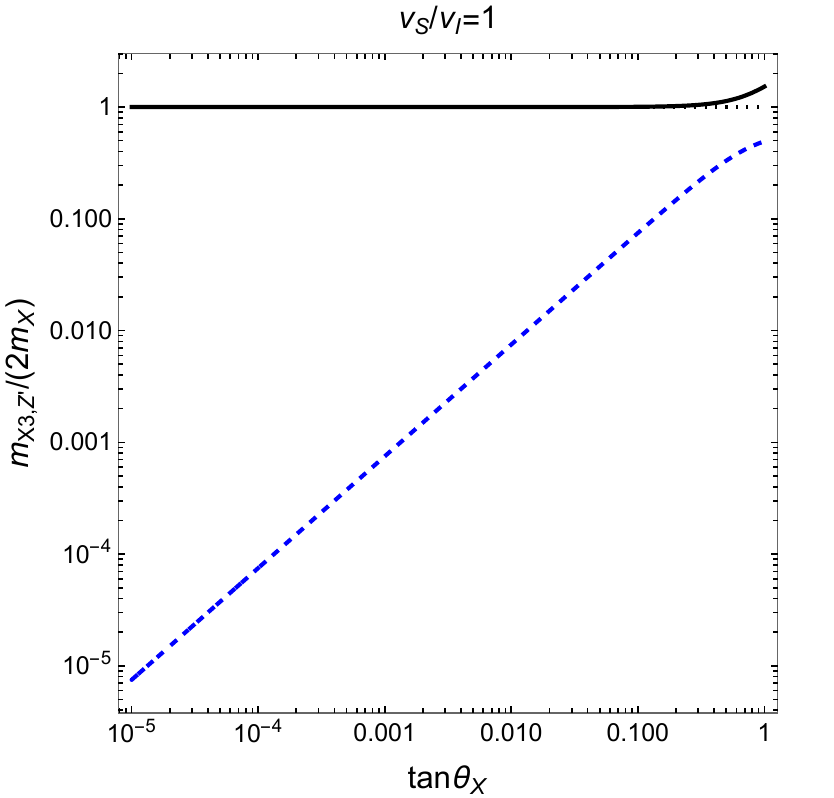} \,\,\,
  \includegraphics[width=0.40\textwidth,clip]{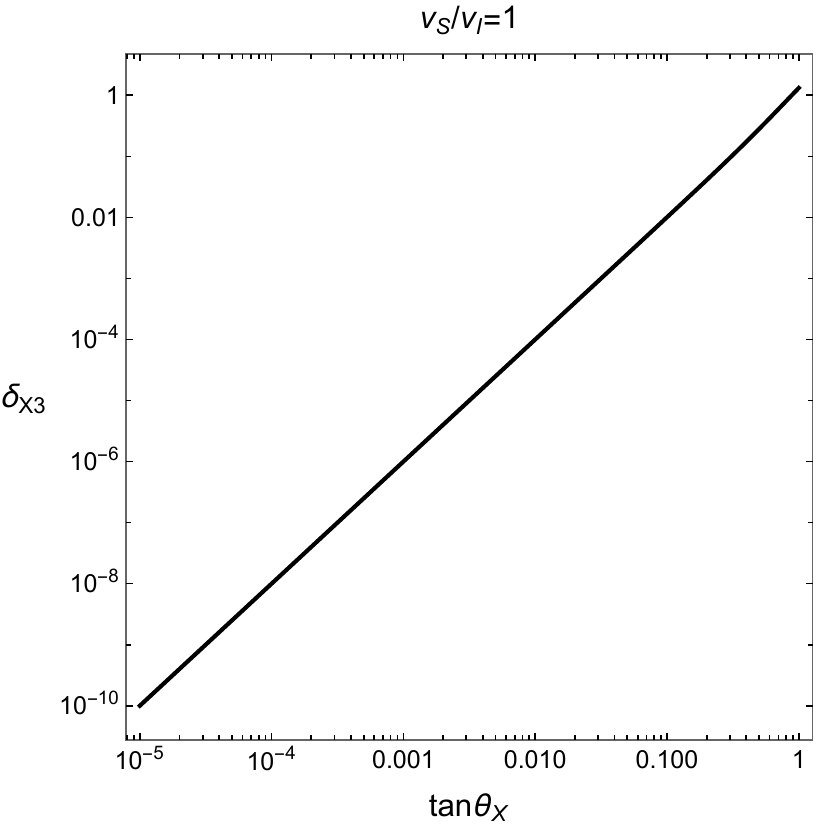}
 \end{center}
\caption{Dark gauge boson masses for the Quintuplet Higgs. (Left) $m_{{\tilde X}_3}/(2m_X)$ and $m_{{\tilde Z}'}/(2m_X)$ as a function of $\tan\theta_X$, in solid and dashed lines, respectively. (Right) $\delta_{{\tilde X}_3}=(m^2_{{\tilde X}_3}-4m^2_X)/(4m^2_X)$ as a function of $\tan\theta_X$. We chose $v_S/v_I=1$ for both plots.  }
\label{fig:masses-r1}
\end{figure}

\begin{figure}[!t]
\begin{center}
 \includegraphics[width=0.40\textwidth,clip]{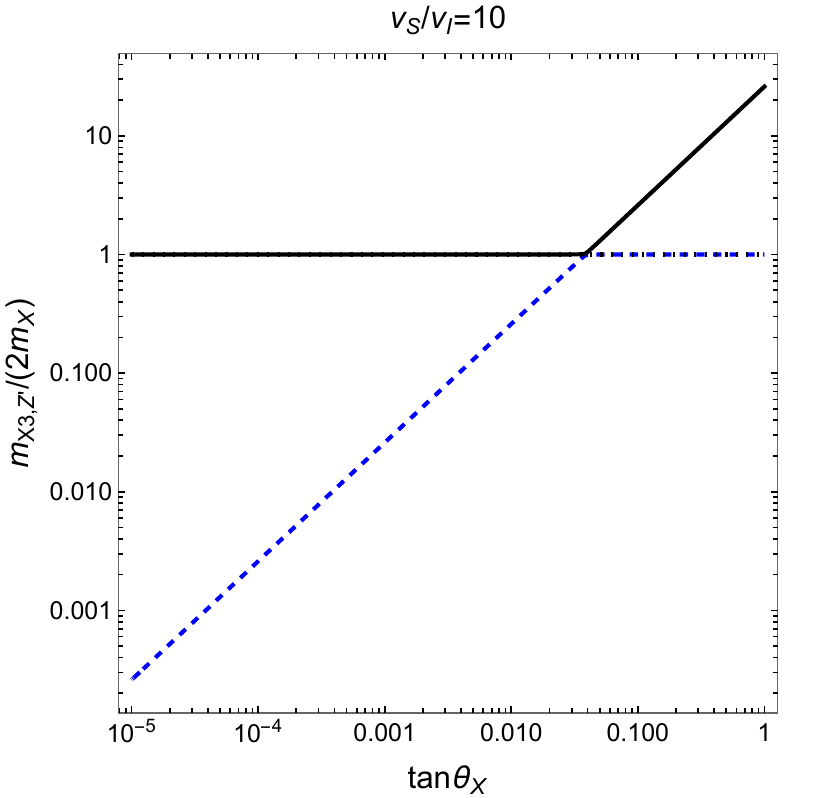} \,\,\,
  \includegraphics[width=0.40\textwidth,clip]{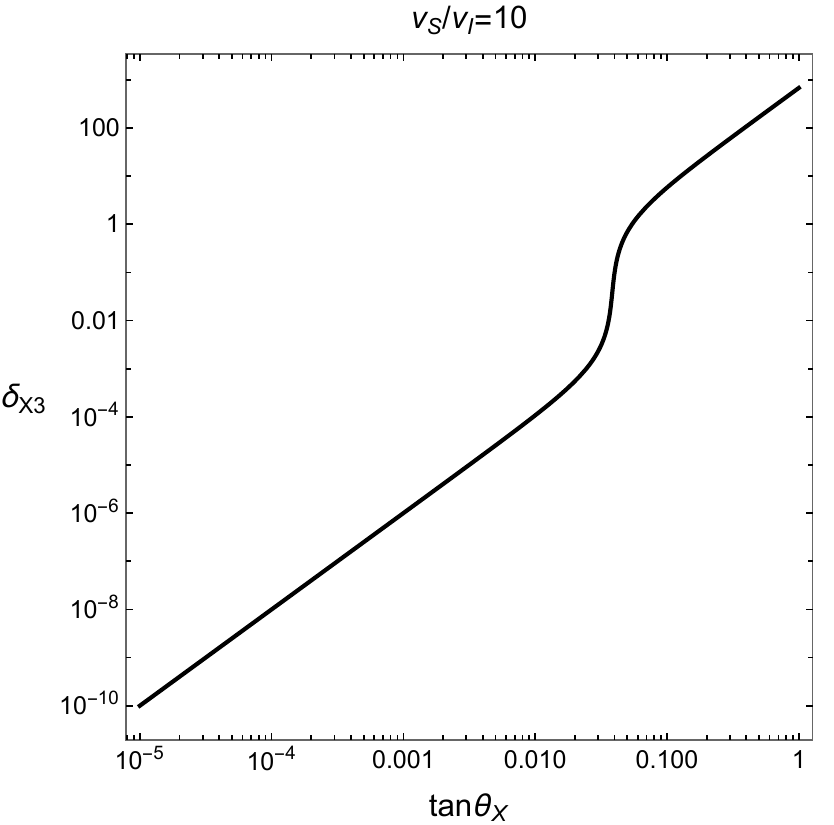}
 \end{center}
\caption{The same as in Fig.~\ref{fig:masses-r1}, but for $v_S/v_I=10$. }
\label{fig:masses-r10}
\end{figure}

\begin{figure}[!t]
\begin{center}
 \includegraphics[width=0.40\textwidth,clip]{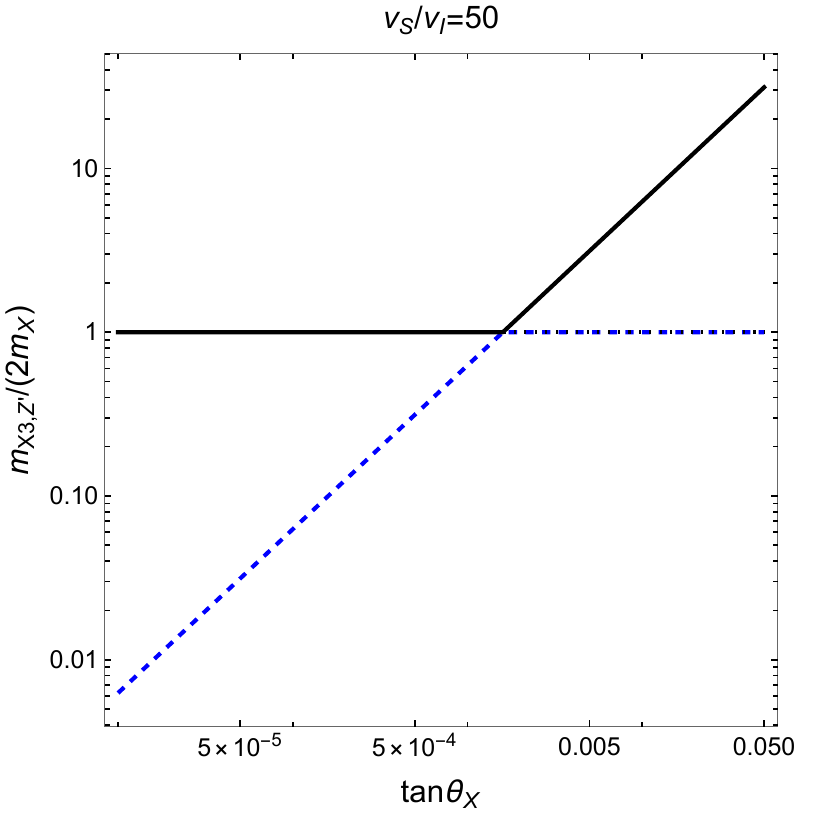} \,\,\,
  \includegraphics[width=0.40\textwidth,clip]{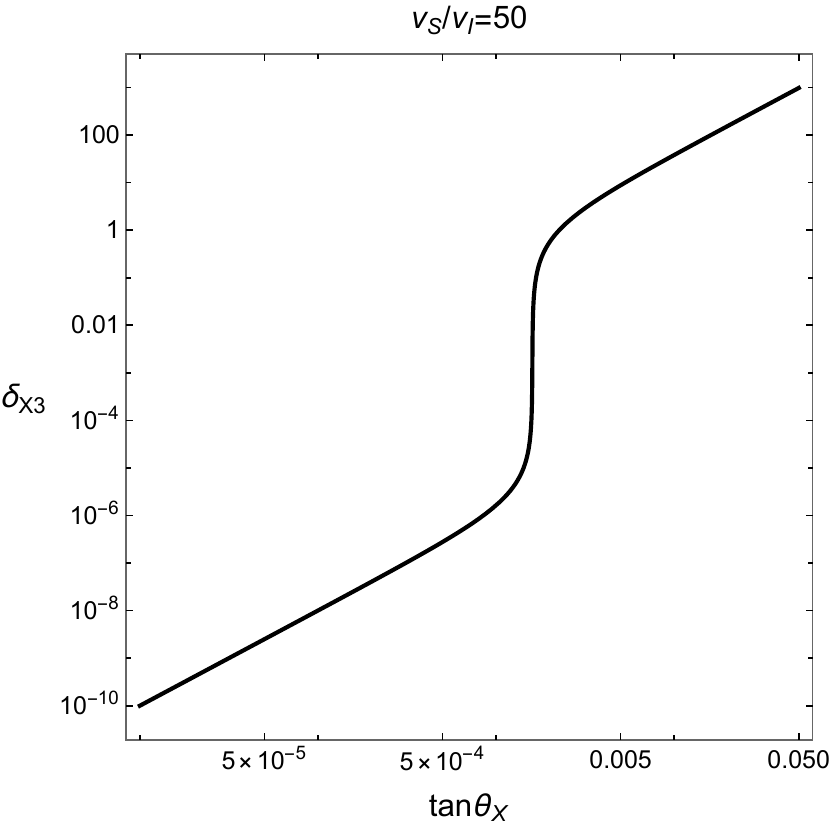}
 \end{center}
\caption{The same as in Fig.~\ref{fig:masses-r1}, but for $v_S/v_I=50$. }
\label{fig:masses-r50}
\end{figure}

In Figs.~\ref{fig:masses-r1}, \ref{fig:masses-r10}, \ref{fig:masses-r50}, we depict the dark gauge boson masses in terms of the vector DM mass $m_X$, namely,  $m_{{\tilde X}_3}/(2m_X)$ and $m_{{\tilde Z}'}/(2m_X)$, and the detuning measure from the resonant condition, $\delta_{{\tilde X}_3}=(m^2_{{\tilde X}_3}-4m^2_X)/(4m^2_X)$, as a function of $\tan\theta_X$. We vary $v_S/v_I=1, 10, 50$ in  Figs.~\ref{fig:masses-r1}, \ref{fig:masses-r10}, \ref{fig:masses-r50}, respectively.  As we increase $v_S/v_I$, the ${\tilde Z}'$ boson gets heavier for the same $\tan\theta_X$ and we need  a smaller value of $\tan\theta_X$  for a sufficiently small  $\delta_{{\tilde X}_3}$. But, for the resonant condition in MW, it is enough to take $\tan\theta_X\sim 3\times 10^{-4}$ for $\delta_{{\tilde X}_3}\sim 10^{-7}$, independent of $v_S/v_I$.

\subsection{Dark gauge interactions}

After taking into account the mixing between $Z'_\mu$ and $X_{3\mu}$, we can rewrite the self-interactions  for $SU(2)_X$ gauge bosons in  eq.~(\ref{self}), in the basis of mass eigenstates,
\bea
{\cal L}_{\rm \rm self}={\cal L}_3 +{\cal L}_4
\eea
with
\bea
{\cal L}_3 &=& -i g_X\cos\theta'_X \bigg[
\left(\partial^\mu X^\nu -\partial^\nu X^\mu\right)
 X^\dagger_\mu {\tilde X}_{3,\nu} -
\left(\partial^\mu X^{\nu\dagger} -\partial^\nu X^{\mu\dagger}\right)
 X_\mu {\tilde X}_{3,\nu} \nonumber \\
&& + X_\mu X^\dagger_\nu\left(\partial^\mu {\tilde X}^\nu_3 -\partial^\nu {\tilde X}^\mu_3\right)
\bigg] \nonumber \\
&&-i g_X\sin\theta'_X \bigg[
\left(\partial^\mu X^\nu -\partial^\nu X^\mu\right)
 X^\dagger_\mu {\tilde Z}'_{\nu} -
\left(\partial^\mu X^{\nu\dagger} -\partial^\nu X^{\mu\dagger}\right)
 X_\mu {\tilde Z}'_{\nu} \nonumber \\
&& + X_\mu X^\dagger_\nu\left(\partial^\mu {\tilde Z}^{\prime\nu} -\partial^\nu {\tilde Z}^{\prime\mu}\right)\bigg], 
\eea
\bea
{\cal L}_4 &=& -{g^2_X\over 2}\left[
\left(X^\dagger_\mu X^\mu\right)^2 - X^\dagger_\mu X^{\mu\dagger}
X_\nu X^\nu \right] \nonumber \\
&&-g^2_X \cos^2\theta'_X\,\left(
X_\mu^\dagger X^\mu {\tilde X}_{\nu,3} {\tilde X}^\nu_3 - X^\dagger_\mu {\tilde X}^\mu_3 X_\nu {\tilde X}^\nu_3 \right) \nonumber \\
&&-g^2_X \sin^2\theta'_X\,\left(
X_\mu^\dagger X^\mu {\tilde Z}'_{\nu} {\tilde Z}^{\prime\nu} - X^\dagger_\mu {\tilde Z}^{\prime\mu} X_\nu {\tilde Z}^{\prime\nu} \right) \nonumber \\
&& -g^2_X\sin\theta'_X \cos\theta'_X \,\left(
2X_\mu^\dagger X^\mu {\tilde X}_{3,\nu} {\tilde Z}^{\prime\nu} - X^\dagger_\mu {\tilde X}^{\mu}_3 X_\nu {\tilde Z}^{\prime\nu}  - X^\dagger_\mu {\tilde Z}^{\prime\mu} X_\nu {\tilde X}^{\nu}_3 \right). 
\eea

As a result, both ${\tilde Z}'$ and ${\tilde X}_3$ couple to the vector DM, communicating to the SM via the gauge interactions of the dark $U(1)'$ or any other $U(1)'$.

\subsection{Decay widths of extra gauge bosons}

We consider the decay rates of the mediator gauge bosons. The isospin-zero components of extra gauge bosons decay by ${\tilde X}_3\to {\bar f}f, W^+W^-,hZ,X^+X^-, {\tilde Z}' s$ and ${\tilde Z}'\to  {\bar f}f, W^+W^-, X^+X^-$, so the total decay rates for ${\tilde X}_3$ and ${\tilde Z}'$ are given by
\bea
\Gamma_{\tilde{X}_3}&=&\Gamma_{\tilde{X}_3\rightarrow f{\bar f}}+\Gamma_{\tilde{X}_3\rightarrow W^+W^-}+\Gamma_{\tilde{X}_3\rightarrow hZ} +\Gamma_{\tilde{X}_3\rightarrow X^+X^-}+\Gamma_{\tilde{X}_3\rightarrow {\tilde Z}' s}, \\
\Gamma_{\tilde{Z}'}&=&\Gamma_{\tilde{Z}'\rightarrow f{\bar f}}+\Gamma_{\tilde{Z}'\rightarrow W^+ W^-}+\Gamma_{\tilde{Z}'\rightarrow X^+X^-}, 
\eea
with
{\small
\bea
\Gamma_{\tilde{X}_3\rightarrow f{\bar f}} &=& \frac{N_c Q_f^2e^2  \varepsilon^2 \sin^2(\theta_X') (2m_{f}^2+m_{\tilde{X}_3}^2)}{12\pi m_{\tilde{X}_3}}\sqrt{1-\frac{4m_{f}^2}{m_{\tilde{X}_3}^2}}, \\
\Gamma_{\tilde{X}_3\rightarrow W^+W^-} &=&\frac{e^2  \varepsilon^2\sin^2(\theta'_X)m_{\tilde{X}_3}}{576\pi m_W^4 }\bigg(1-\frac{4m_W^2}{m_{\tilde{X}_3}^2}\bigg)^{3/2} \Big(12 m_W^4+20m_W^2 m_{\tilde{X}_3}^2+m_{\tilde{X}_3}^4\Big), \\
\Gamma_{\tilde{X}_3\rightarrow hZ} &=&\frac{ \varepsilon^2 \sin^2(\theta'_X)t^2_W m_{\tilde{Z}'}^4}{144\pi m_{\tilde{X}_3}^3 m^2_Z v^2} \sqrt{1-\frac{(m_h+m_Z)^2}{m_{\tilde{X}_3}^2 }}\sqrt{1-\frac{(m_h-m_Z)^2}{m_{\tilde{X}_3}^2 } }  \nonumber \\
&&\times\Big(m^4_h-2m^2_h m_{\tilde{X}_3}^2-2m^2_h m^2_Z+m_{\tilde{X}_3}^4+10 m_{\tilde{X}_3}^2 m^2_Z+m^4_Z \Big),\\
\Gamma_{\tilde{X}_3\rightarrow X^+X^-} &=& \frac{g_X^2 \cos^2(\theta_X')m_{\tilde{X}_3}}{192\pi}\bigg(\frac{m_{\tilde{X}_3}}{m_X}\bigg)^4\bigg(1-\frac{4m_X^2}{m_{\tilde{X}_3}^2}\bigg)^{3/2}\, \bigg[ 1+20\bigg(\frac{m_X}{m_{\tilde{X}_3}}\bigg)^2+12\bigg(\frac{m_X}{m_{\tilde{X}_3}}\bigg)^4\bigg], \label{X3-XX} \\
\Gamma_{\tilde{X}_3\rightarrow {\tilde Z}' s} &=& \frac{\sin^2(2\theta'_X) q^2_S g^2_{Z'}}{576\pi m^3_{\tilde{X}_3} } \sqrt{1-\frac{(m_s+m_{\tilde{Z}'})^2}{m_{\tilde{X}_3}^2 }}\sqrt{1-\frac{(m_s-m_{\tilde{Z}'})^2}{m_{\tilde{X}_3}^2 } }\nonumber \\
&&\times \Big((m_{\tilde{X}_3}^2 -m^2_s)^2+m_{\tilde{Z}'}^4+2m_{\tilde{Z}'}^2(m_{\tilde{X}_3}^2 +4 m_{\tilde{X}_3}^2-m^2_s)\Big),
\eea
}
and
{\small
\bea
\Gamma_{\tilde{Z}'\rightarrow f{\bar f}} &=& \frac{N_c Q_f^2e^2 \varepsilon^2 \cos^2(\theta_X') (2m_{f}^2+m_{\tilde{Z}'}^2)}{12\pi m_{\tilde{Z}'}}\sqrt{1-\frac{4m_{f}^2}{m_{\tilde{Z}'}^2}}, \\
\Gamma_{\tilde{Z}'\rightarrow W^+ W^-} &=& \frac{e^2  \varepsilon^2\cos^2(\theta'_X)m_{\tilde{Z}'}}{576\pi m_W^4 }\bigg(1-\frac{4m_W^2}{m_{\tilde{Z}'}^2}\bigg)^{3/2} \Big(12 m_W^4 +20m_W^2m_{\tilde{Z}'}^2+m_{\tilde{Z}'}^4\Big), \\
\Gamma_{\tilde{Z}'\rightarrow X^+X^-} &=& \frac{g_X^2 \sin^2(\theta_X')m_{\tilde{Z}'}}{192\pi}\bigg(\frac{m_{\tilde{Z}'}}{m_X}\bigg)^4\bigg(1-\frac{4m_X^2}{m_{\tilde{Z}'}^2}\bigg)^{3/2}\, \bigg[ 1+20\bigg(\frac{m_X}{m_{\tilde{Z}'}}\bigg)^2+12\bigg(\frac{m_X}{m_{\tilde{Z}'}}\bigg)^4\bigg]. 
\eea
}
Here, $\varepsilon\equiv \cos\theta_W \tan\xi\simeq \cos\theta_W \xi$.
For $m_{{\tilde X}_3}\simeq 2m_X\gtrsim m_{\tilde{Z}'}$, we can ignore the decay mode, $\tilde{Z}'\rightarrow X^+X^-$.

For the s-channel resonant condition with $m_{{\tilde X}_3}\simeq 2m_X$ and $|\theta'_X|\simeq |\theta_X|\ll 1$, the decay rate for $\tilde{X}_3\rightarrow X^+X^-$ in eq.~(\ref{X3-XX}) becomes
\bea
\Gamma_{\tilde{X}_3\rightarrow X^+X^-} \simeq \frac{9}{8\pi}\,g^2_X m_X \bigg(1-\frac{4m_X^2}{m_{\tilde{X}_3}^2}\bigg)^{3/2}.
\eea
The total decay rate for ${\tilde X}_3$ is dominated by $\tilde{X}_3\rightarrow X^+X^-$ for $m_{\tilde{X}_3}<m_{\tilde{Z}'}+m_s$, but once  $\tilde{X}_3\rightarrow {\tilde Z}' s$ is open for $m_{\tilde{X}_3}>m_{\tilde{Z}'}+m_s$, it can dominate the total decay rate  for ${\tilde X}_3$. 

\begin{figure}[!t]
\begin{center}
 \includegraphics[width=0.40\textwidth,clip]{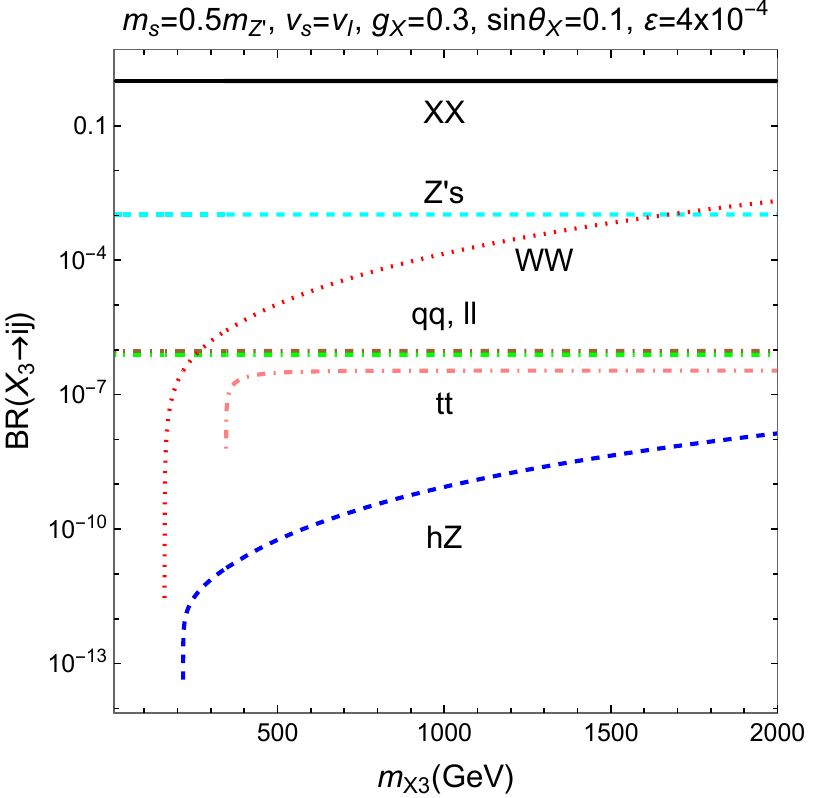} \,\,\,
  \includegraphics[width=0.40\textwidth,clip]{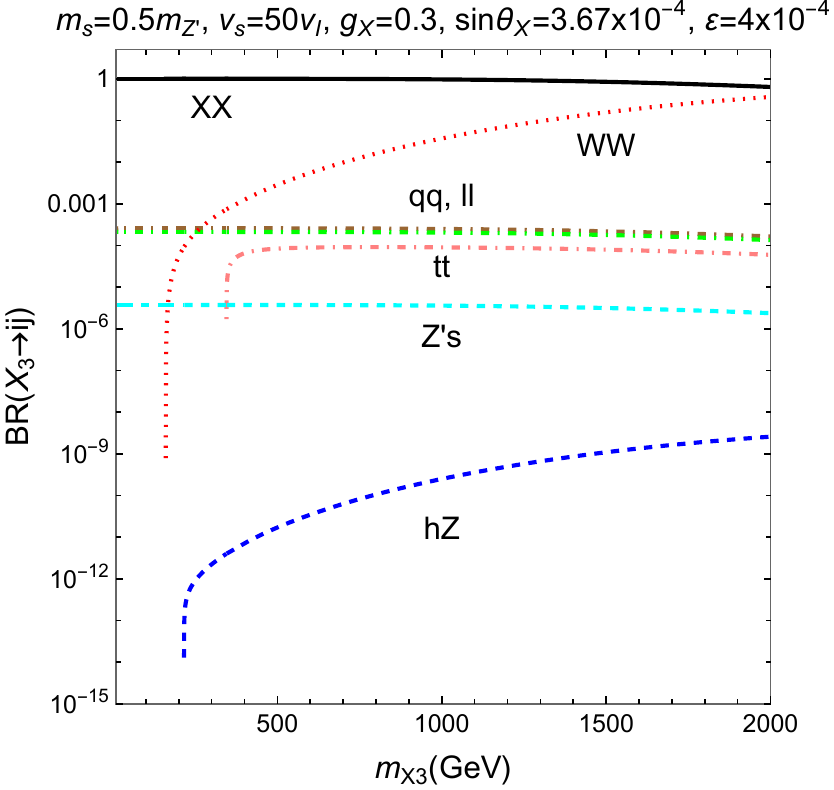}
 \end{center}
\caption{Decay branching ratios for ${\tilde X}_3$ in Model I (with gauge kinetic mixing). }
\label{fig:X3BR1}
\end{figure}

\begin{figure}[!t]
\begin{center}
 \includegraphics[width=0.40\textwidth,clip]{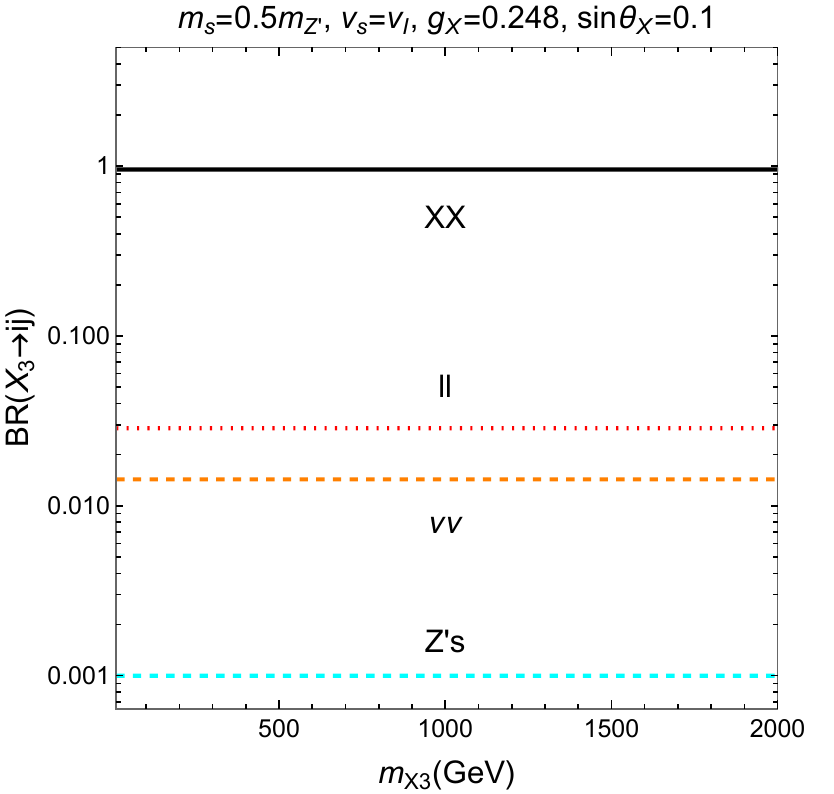} \,\,\,
 \includegraphics[width=0.40\textwidth,clip]{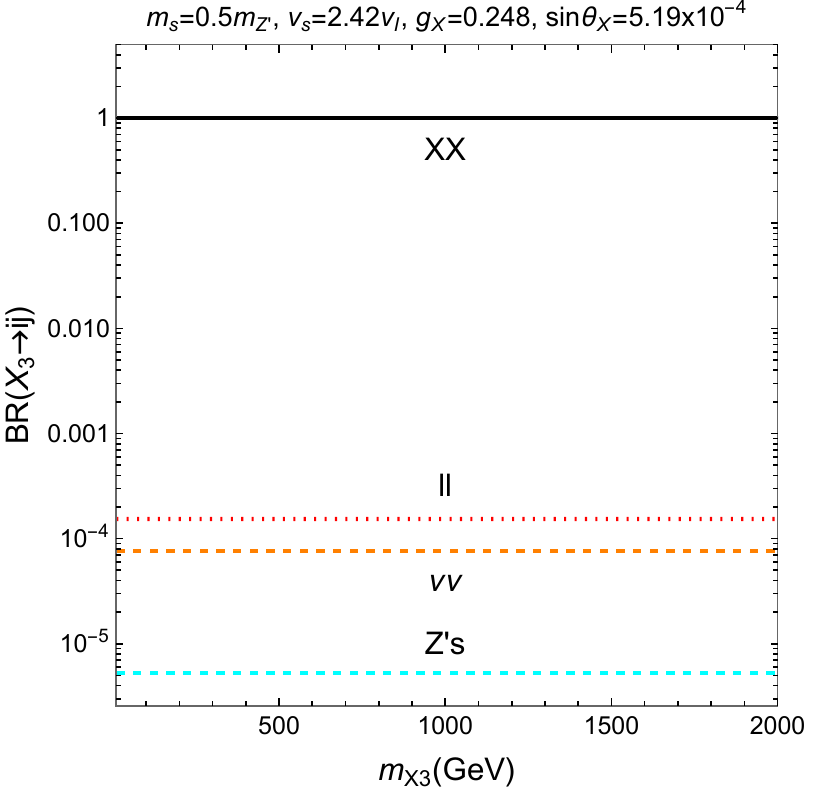} 
  \end{center}
\caption{Decay branching ratios for ${\tilde X}_3$ in Model III (with $U(1)_{L_\mu-L_\tau}$). }
\label{fig:X3BR2}
\end{figure}

In Figs.~(\ref{fig:X3BR1}) and (\ref{fig:X3BR2}), we show the decay branching ratios for ${\tilde X}_3$ as a function of the resonance mass in Model I and Model III, respectively. In the left(right) plot in Fig.~(\ref{fig:X3BR1}) for Model I, we chose $\sin\theta_X=0.1(3.67\times 10^{-4})$ and $v_S/v_I=1(50)$, and set $\varepsilon=4\times 10^{-4}$ in common. Then, we find that the invisible decay mode of  ${\tilde X}_3$ into a DM pair is dominant in both plots. The $WW$ mode is dominant among the visible decay modes once kinematically open.  

In the left(right) plot in Fig.~(\ref{fig:X3BR2}) for Model III, we chose $\sin\theta_X=0.1, 5.19\times 10^{-4}$, and $v_S/v_I=1(2.42)$.  In this case, the invisible decay mode of  ${\tilde X}_3$ into a DM pair is dominant in both plots while the decay modes into the SM particles are lepton-dominated.

\begin{figure}[!t]
\begin{center}
  \includegraphics[width=0.40\textwidth,clip]{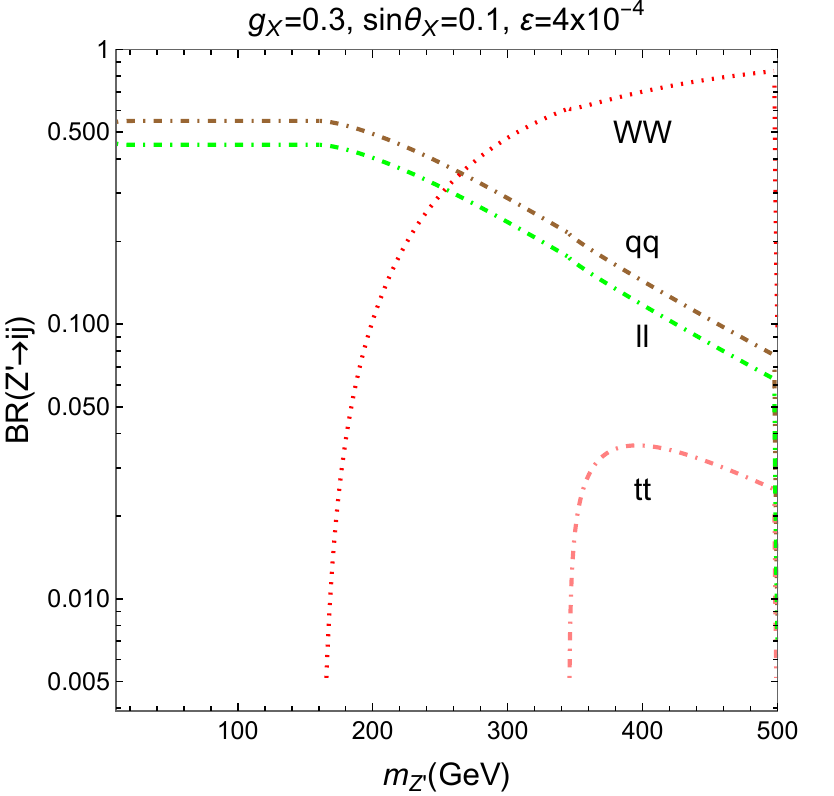} \,\,\,
   \includegraphics[width=0.40\textwidth,clip]{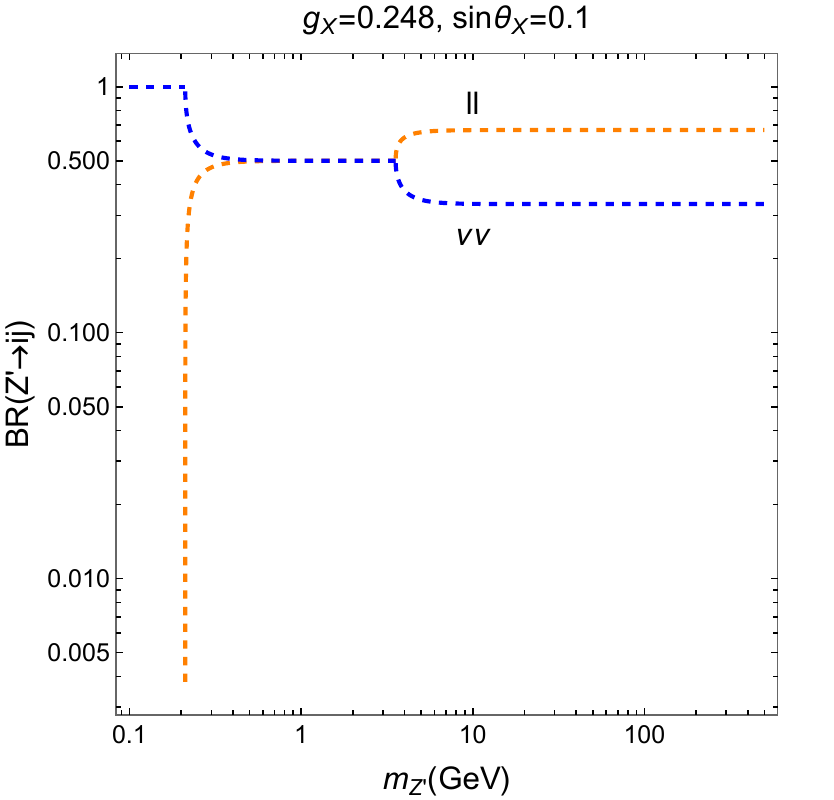} 
 \end{center}
\caption{ Decay branching ratios for ${\tilde Z}'$ in Model I (with gauge kinetic mixing) on left and Model III (with $U(1)_{L_\mu-L_\tau}$) on right. }
\label{fig:ZpBR1}
\end{figure}

In Fig.~\ref{fig:ZpBR1}, we also show the decay branching ratios for ${\tilde Z}'$ as a function of the resonance mass in Model I and Model III, in the left and right plots, respectively. As ${\tilde Z}'\to XX$ is forbidden kinematically, the decay branching ratios for ${\tilde Z}'$ depend only on the decay modes into the SM particles. As shown in the left plot (Model I), ${\tilde Z}'$ decays into $WW$ and light charged fermions dominantly. On the other hand, from the right plot (Model III),  ${\tilde Z}'$ decays into $\nu{\bar\nu}$ and $l{\bar l}$ in the two heavier generations with comparable branching ratios. 

\subsection{Quintuplet Higgs masses and mixing}

We also discuss the Higgs mixing with the quintuplet Higgs after the dark gauge symmetries are broken spontaneously.

From eq.~(\ref{su2gauge}), we take the quintuplet Higgs to be $F=Q_5= \big(h^{(4)},h^{(3)},h^{(2)},0,\frac{1}{\sqrt{2}}(v_{Q_5} + h_{Q_5})\big)^T$  in unitary gauge and the singlet scalar to $S=\frac{1}{\sqrt{2}}(v_S+ s)$.  
Then, ignoring the mixing quartic couplings for $S$, we find  the VEVs of the SM Higgs and dark Higgs, as follows,
\bea
v^2 &=& \frac{2\big(2(\lambda_{Q_5}-4{\tilde\lambda}_{Q_5})m^2_H-\lambda_{Q_5 H}m^2_{Q_5}\big)}{4\lambda_H (\lambda_{Q_5}-4{\tilde\lambda}_{Q_5})-\lambda^2_{Q_5 H}}, \\
v^2_{Q_5}&=&\frac{2\big(2\lambda_H m^2_{Q_5} - \lambda_{Q_5 H}m^2_H \big) }{4\lambda_H (\lambda_{Q_5}-4{\tilde\lambda}_{Q_5})-\lambda^2_{Q_5 H}},
\eea 
with $\lambda_{Q_5}>4{\tilde\lambda}_{Q_5}$, and $v_S=m_S/\sqrt{\lambda_S}$.
Then, we obtain the dark Higgs masses as
\bea
m^2_{h^{(2)}}&=& 4{\tilde\lambda}_{Q_5} v^2_{Q_5}-\frac{1}{2}\lambda_{Q_5 H} v^2, \\
m^2_{h^{(3)}}&=& 6{\tilde\lambda}_{Q_5} v^2_{Q_5}-\frac{1}{2}\lambda_{Q_5 H} v^2, \\
m^2_{h^{(4)}}&=& 8{\tilde\lambda}_{Q_5} v^2_{Q_5}-\frac{1}{2}\lambda_{Q_5 H} v^2.
\eea
Thus, we need ${\tilde\lambda}_{Q_5}>\frac{1}{16}\lambda_{Q_5 H} \frac{v^2}{v^2_{Q_5}}$ for positive squared masses for dark Higgs scalars. We note that the dark Higgs scalar masses are ordered by $m_{h^{(4)}}>m_{h^{(3)}}>m_{h^{(2)}}$.

In the presence of the mixing quartic couplings, the squared mass matrix for CP-even scalars in the basis of $(h,h_{Q_5},s)$ is given by
\bea
{\cal M}^2= \left(\begin{array}{ccc} 2\lambda_H v^2 & \lambda_{Q_5 H} v_{Q_5}v & \lambda_{SH} v_S v \\  \lambda_{Q_5 H} v_{Q_5}v   & 2(\lambda_{Q_5}-4{\tilde\lambda}_{Q_5}) v^2_{Q_5} & \lambda_{Q_5 S} v_S v_{Q_5} \\  \lambda_{SH} v_S v   &  \lambda_{Q_5 S} v_S v_{Q_5} & 2\lambda_S v^2_S  \end{array} \right).
\eea
Since the mixing between $h_{Q_5}$ and $h$ is directly relevant for the vector DM interactions with the SM, we  take $\lambda_{SH}=\lambda_{Q_5 S}=0$ for simplicity. Then, $h$ and $h_{Q_5}$mixes by
\bea
\left(\begin{array}{c} h \\ h_{Q_5} \end{array} \right)=\left(\begin{array}{cc} \cos\theta & -\sin\theta \\  \sin\theta & \cos\theta \end{array}  \right) \left(\begin{array}{c} h_1 \\ h_2\end{array}  \right).
\eea
The mass eigenvalues are given by
\bea
m^2_{h_{1,2}} =\frac{1}{2}\left[m^2_h+m^2_{h_{Q_5}}\pm (m^2_h-m^2_{h_{Q_5}}) \sqrt{1+\frac{4\lambda^2_{Q_5 H} v^2 v^2_{h_{Q_5}}}{(m^2_h-m^2_{h_{Q_5}})^2} }\right],
\eea
and the mixing angle is given by
\bea
\tan 2\theta=\frac{2\lambda_{Q_5 H} v_{Q_5} v}{m^2_h-m^2_{h_{Q_5}}}.
\eea
Here, $m^2_h=2\lambda_H v^2$ and $m^2_{h_{Q_5}}=2(\lambda_{Q_5}-4{\tilde\lambda}_{Q_5}) v^2_{Q_5}$.
The mass eigenvalue for the singlet scalar $s$ is $m^2_s=2\lambda_S v^2_S$.

For the later discussion, for simplicity, we ignore the Higgs mixing in the benchmark models and focus on the gauge kinetic mixing or the interactions of the extra $U(1)'$ symmetries.

\subsection{Gauge interactions for the quintuplet Higgs}

We also show the dark gauge interactions for the extra scalar fields coming from the quintuplet Higgs.

We can expand the kinetic terms for the quintuplet Higgs in the basis of $(X_\mu, X_{3\mu}, Z'_\mu)$, as follows,
\bea
{\cal L}_{Q_5,{\rm kin}} &=&\Big|\partial_\mu h^{(4)}-i\sqrt{2}g_X X^\dagger_\mu h^{(3)}-2i (g_X X_{3\mu}+g_{Z'}Z'_\mu) h^{(4)} \Big|^2 \nonumber \\
&& +\bigg| \partial_\mu h^{(3)} -i\sqrt{2} g_X \Big(X_\mu h^{(4)}+\sqrt{\frac{3}{2}} X^\dagger_\mu h^{(2)} \Big)-i (g_X X_{3\mu} +2 g_{Z'} Z'_\mu )h^{(3)} \bigg|^2 \nonumber \\
&& + \Big|\partial_\mu h^{(2)}-i\sqrt{3} g_X X_\mu h^{(3)}-2ig_{Z'} Z'_\mu h^{(2)} \Big|^2 \nonumber \\
&&+ 2g^2_X \bigg|\sqrt{\frac{3}{2}} X_\mu h^{(2)} +\frac{1}{\sqrt{2}}(v_{Q_5}+h_{Q_5}) X^\dagger_\mu \bigg|^2 \nonumber \\
&&+\frac{1}{2}\Big(\partial_\mu h_{Q_5}\Big)^2+ 2(v_{Q_5}+h_{Q_5})^2 (g_X X_{3\mu}- g_{Z'}Z'_\mu)^2.
\eea
As a result, there are gauge interactions between dark Higgs and $SU(2)$ vector dark matter. 
In particular, $X_{3\mu}-h^{(4)}-(h^{(4)})^*$ and $X_{3\mu}-h^{(3)}-(h^{(3)})^*$ vertices are  responsible for resonant annihilation channels with $X_{3\mu}$  such as $X_+X_-\to h^{(3)} (h^{(3)})^*, h^{(4)} (h^{(4)})^*$ for $m_{h^{(3)}}, m_{h^{(4)}}<m_X$.
But, for $X_\pm$ to be stable for dark matter, we need to impose $m_X<m_{h^{(3)}}+m_{h^{(2)}}$ and  $m_X<m_{h^{(3)}}+m_{h^{(4)}}$. 

We note that $h^{(3)}, h^{(4)}$ would decay by $h^{(3)}\to h^{(2)}+X_+$ for $m_{h^{(3)}}> m_{h^{(2)}}+m_X$ and $h^{(4)}\to h^{(3)}+X_+$ for $m_{h^{(4)}}> m_{h^{(3)}}+m_X$, whereas $h^{(2)}$ would decay by $h^{(2)}\to X_- X_-$ for $m_{h^{(2)}}>2m_X$.

We note that in the presence of a gauge kinetic mixing,  there is an exotic decay mode for the SM-like Higgs into one ${\tilde Z}'$, i.e. $h_1\to {\tilde Z} {\tilde Z}'$, with the decay rate,
\bea
\Gamma_{h_1\to {\tilde Z} {\tilde Z}'}&=&\frac{\varepsilon^2 \cos^2\theta \cos^2(\theta'_X)t_W^2 m_{{\tilde Z}'}^2}{16\pi m_h m_Z^2 v^2}\sqrt{1-\frac{(m_Z+m_{{\tilde Z}'})^2}{m^2_h}}\sqrt{1-\frac{(m_Z-m_{{\tilde Z}'})^2}{m^2_h}} \nonumber \\
&&\times \Big(m^4_h-2m^2_h m_Z^2-2m^2_hm_{{\tilde Z}'}^2 +m^4_Z +10m^2_Z m_{{\tilde Z}'}^2+ m_{{\tilde Z}'}^4\Big).
\eea
Here, we used the notation for the Higgs mass, $m_h=m_{h_1}$.

\section{Dark matter relic density}

In this section, we consider the cross sections for DM annihilating into either the dark sector  or SM particles, and the resultant Boltzmann equations for determining the relic density.
We also discuss the thermal average of the annihilation cross sections with $s$-channel resonances.

\subsection{DM annihilation cross sections}

We first consider the annihilation channels with the $s$-channel resonances through $Z'$ portal. There are DM annihilation channels, $X_+X_-\to  f{\bar f}$, with $f$ being all the SM charged fermions for dark $U(1)'$ or $U(1)'$-charged fermions, and $X_+X_-\to W^+W^-, hZ$ for dark $U(1)'$ only, 

\underline {\bf DM annihilations into the SM}:

The annihilation cross section for $X_+ X_-\rightarrow f{\bar f}$ is before thermal average \cite{VDM}, 
\bea
(\sigma v_{\rm rel})_{X_+X_-\rightarrow f{\bar f}}&=& \frac{N_c Q^2_f e^2 \varepsilon^2 g_X^2}{16\pi}  \sin^2(2\theta'_X) (m_f^2+2m_X^2)  \sqrt{1-\frac{m_f^2}{m_X^2}}\, v_{\rm rel}^2\nonumber \\
&&\times\left| \frac{1}{s-m_{\tilde{X}_3}^2+i m_{\tilde{X}_3} \Gamma_{\tilde{X}_3}}-\frac{1}{s-m_{\tilde{Z}'}^2+im_{\tilde{Z}'} \Gamma_{{\tilde Z}'} } \right|^2,
\eea
where $s=4m^2_X\big(1+\frac{1}{4}v^2_{\rm rel}\big)$ in the non-relativistic limit, $Q_f$ is the electric charge for $f$, and $N_c$ is the number of colors for $f$.
Then, near the resonance of ${\tilde X}_3$ with $m_{{\tilde X}_3}\simeq 2m_X$, the above annihilation cross section becomes approximated to
\bea
(\sigma v_{\rm rel})_{X_+X_-\rightarrow f{\bar f}}&\simeq& \frac{N_c Q^2_f e^2 \varepsilon^2 g_X^2}{16\pi}  \sin^2(2\theta'_X) (m_f^2+2m_X^2)  \sqrt{1-\frac{m_f^2}{m_X^2}}\, v_{\rm rel}^2\nonumber \\
&&\times \frac{1}{\big(s-m_{\tilde{X}_3}^2\big)^2+m^2_{\tilde{X}_3} \Gamma^2_{\tilde{X}_3} }. \label{ff}
\eea
In this case, there is an overall suppression in the cross section, due to a small gauge kinetic mixing for the consistency with direct detection and collider constraints and a small dark Weinberg angle for the resonant mass condition in eq.~(\ref{resmass}).
We note that  for $U(1)_{B-L}$ or  $U(1)_{L_\mu-L_\tau}$ without a gauge kinetic mixing, the annihilation cross sections for $X_+ X_-\rightarrow f{\bar f}$ get modified. For instance,  for $U(1)_{B-L}$,  $e\,\varepsilon$ in eq.~(\ref{ff}) is replaced by $\frac{1}{3}g_{Z'}$ for quarks and $g_{Z'}$ for leptons, respectively, and we need to add the extra annihilation channels with $f=\nu_e,\nu_\mu,\nu_\tau$. For  $U(1)_{L_\mu-L_\tau}$,  we need to take only $f=\mu,\tau,\nu_\mu, \nu_\tau$ and $e\,\varepsilon$ in eq.~(\ref{ff}) is replaced by $g_{Z'}$.

Similarly, there is another resonant annihilation channel, $X_+ X_-\rightarrow W^+W^-$, with the corresponding cross section,
\bea
(\sigma v_{\rm rel})_{X_+X_-\rightarrow W^+W^-} &\simeq& \frac{e^2 \varepsilon^2 g_X^2\sin^2(2\theta'_X)}{36\pi m^4_W} \sqrt{1-\frac{m_W^2}{m_X^2}}\, v_{\rm rel}^2 \nonumber  \\
&&\times \Big(4m^6_X+19 m^2_W m^4_X-20 m^4_W m^2_X-3m^6_W\Big) \nonumber \\
&&\times \left| \frac{1}{s-m_{\tilde{X}_3}^2+i m_{\tilde{X}_3} \Gamma_{\tilde{X}_3}}-\frac{1}{s-m_{\tilde{Z}'}^2+im_{\tilde{Z}'} \Gamma_{{\tilde Z}'} } \right|^2. \label{WW}
\eea
We note that the cross section for $X_+ X_-\rightarrow W^+W^-$, once kinematically open, becomes much larger than the one for $X_+ X_-\rightarrow f{\bar f}$ for a relatively heavy dark matter with $m_X\gg m_W$, due to the enhancement with the longitudinal components of W bosons. This result is in contrast with the case for  $U(1)_{L_\mu-L_\tau}$ or $U(1)_{B-L}$ where there is no $WW$ channel \cite{resDM}. 

We also note that  there is another resonant annihilation channel, $X_+X_-\to h Z$, with the corresponding cross section  for $m_{Z'}\lesssim m_Z$,
\bea
(\sigma v_{\rm rel})_{X_+X_-\rightarrow hZ} &\simeq&\frac{\varepsilon^2 g^2_X t^2_W m^4_{Z'} \sin^2(2\theta'_X)}{576 \pi m^2_X m^2_Z v^2}\, \sqrt{1-\frac{(m_h-m_Z)^2}{4m^2_X}}\,\sqrt{1-\frac{(m_h+m_Z)^2}{4m^2_X}} \, v_{\rm rel}^2 \nonumber \\
&&\times \Big(m^4_Z+(m_h^2-4m^2_X)^2+2m^2_Z (23m^2_X-m^2_h)\Big)\nonumber \\
&&\times  \left| \frac{1}{s-m_{\tilde{X}_3}^2+i m_{\tilde{X}_3} \Gamma_{\tilde{X}_3}}-\frac{1}{s-m_{\tilde{Z}'}^2+im_{\tilde{Z}'} \Gamma_{{\tilde Z}'} } \right|^2.
\eea 
Then, we find that $X_+X_-\to h Z$ is negligible as compared to $X_+X_-\to f{\bar f}$ and $X_+X_-\to W^+ W^-$.
Moreover, the $X_+X_-\to h Z'$ channel is more suppressed by the factor of $(\varepsilon m^2_{Z'}/m^2_Z)^2$, relative to the one for $X_+X_-\to h Z$.

Next we consider the DM annihilations in the dark sector, which are independent of a particular realization of the $U(1)'$ in the presence of a small gauge kinetic mixing, depending on the dark gauge interactions and the dark Higgs representations. 

\underline {\bf DM annihilations into the dark sector}:

First, when the extra dark Higgs scalars other than $h_{Q_5}$ are decoupled, namely, $m_{h^{(i)}}>m_X$, the non-resonant channel, $X_+ X_-\to h_{Q_5} h_{Q_5}$, contribute dominantly. For a vanishing Higgs mixing, the corresponding annihilation cross section is dominated by $s$-wave and it is given by 
\bea
(\sigma v_{\rm rel})_{X_+X_-\rightarrow  h_{Q_5} h_{Q_5}}&=& \frac{g_X^4 \cos^4\theta'_X\sqrt{1-\frac{m^2_{h_{Q_5}}}{m^2_{X}}}}{72\pi m_X^2 (m^2_{h_{Q_5}}-4m^2_{X})^2(m^2_{h_{Q_5}}-2m^2_{X})^2}\, \Big(11m^8_{h_{Q_5}}-80 m^6_{h_{Q_5}}m^2_X \nonumber \\
&&+240 m^4_{h_{Q_5}} m^4_X-320 m^2_{h_{Q_5}} m^6_X+176 m_X^8 \Big).
\eea

There are also suppressed non-resonant annihilations into the dark sector due to the dark Weinberg angle, such as $X_+X_-\to {\tilde Z}'{\tilde Z}'$ for $m_X> m_{{\tilde Z}'}$ and $X_+X_-\to {\tilde Z}'s$ for $2m_X> m_{{\tilde Z}'}+m_s$. 
The annihilation cross section for $X_+X_-\to {\tilde Z}'{\tilde Z}'$  is 
\bea
(\sigma v_{\rm rel})_{X_+X_-\rightarrow {\tilde Z}' {\tilde Z}'}&=&\frac{g^4_X \sin^4\theta'_X}{144\pi m_X^6 m_{{\tilde Z}'}^4(m_{{\tilde Z}'}^2-2m^2_X)^2}\, \Big[ 36m^{12}_X-68 m^{10}_X m_{{\tilde Z}'}^2+161 m^8_X  m_{{\tilde Z}'}^4\nonumber \\
&&-160 m^6_X m_{{\tilde Z}'}^6+140 m^4_X  m_{{\tilde Z}'}^8-16 m^2_X  m_{{\tilde Z}'}^{10}+3  m_{{\tilde Z}'}^{12}  \Big)\sqrt{1-\frac{ m_{{\tilde Z}'}^2}{m^2_X}}.
\eea
Thus, the  $X_+X_-\to {\tilde Z}'{\tilde Z}'$ channel is $s$-wave dominated, but it is suppressed for a small dark Weinberg angle.
On the other hand, the annihilation cross section for $X_+X_-\to {\tilde Z}'s$ is
\bea
(\sigma v_{\rm rel})_{X_+X_-\rightarrow {\tilde Z}'s}&=& \frac{g^2_X \cos^2\theta'_X\sin^2(2\theta'_X)\,q^2_S g^2_{Z'} }{1152\pi m^2_X }\, v^2_{\rm rel}\sqrt{1-\frac{(m_{{\tilde Z}'}+m_s)^2}{4m^2_X}}\sqrt{1-\frac{(m_{{\tilde Z}'}-m_s)^2}{4m^2_X}} \nonumber \\
&&\times\Big((4m^2_X-m^2_s)^2 +m_{{\tilde Z}'}^4 +2m_{{\tilde Z}'}^2 (23 m^2_X-m^2_s)\Big) \nonumber \\
&&\times \left|\frac{1}{s-m_{\tilde{X}_3}^2+i m_{\tilde{X}_3} \Gamma_{\tilde{X}_3}}- \frac{1}{s-m_{\tilde{Z}'}^2+i m_{\tilde{Z}'} \Gamma_{\tilde{Z}'}} \right|^2.
\eea
Then, the $X_+X_-\to {\tilde Z}'s$ channel is suppressed due to the $p$-wave nature and for a small $Z'$ coupling. 
We note that $X_+X_-\to {\tilde Z}'{\tilde X}_3$ or  $X_+X_-\to {\tilde X}_3 s$ are forbidden kinematically for $m_{{\tilde X}_3}\sim 2m_X$.

For $m_{{\tilde X}_3}+m_{h_{Q_5}}<2m_X$, $X_+ X_-\rightarrow {\tilde X}_3 h_{Q_5}$ can be also open.  This channel can be also enhanced for a small velocity of dark matter, with the corresponding cross section being
\bea
(\sigma v_{\rm rel})_{X_+X_-\rightarrow  {\tilde X}_3 h_{Q_5}}&=&  \frac{\cos^2\theta'_X m^2_{{\tilde X}_3}}{288\pi m^4_X}\,  v^2_{\rm rel}\,  \cdot \left|\frac{\cos^2\theta'_X}{s-m_{\tilde{X}_3}^2+i m_{\tilde{X}_3} \Gamma_{\tilde{X}_3}}+ \frac{\sin^2\theta'_X}{s-m_{\tilde{Z}'}^2+i m_{\tilde{Z}'} \Gamma_{\tilde{Z}'}} \right|^2\nonumber \\
&&\quad\times \bigg((m_{h_{Q_5}}^2-4m^2_X)^2+ m^4_{{\tilde X}_3}+2m^2_{{\tilde X}_3}(23 m^2_X-m_{h_{Q_5}}^2) \bigg) \nonumber \\
&&\quad \times \bigg(1-\frac{(m_{{\tilde X}_3}+m_{h_{Q_5}})^2}{4m_X^2}\bigg)^{1/2} \bigg(1-\frac{(m_{{\tilde X}_3}-m_{h_{Q_5}})^2}{4m_X^2}\bigg)^{1/2}.
\eea
However, $X_+ X_-\rightarrow {\tilde X}_3 h_{Q_5}$ is off-resonance, because $m_{{\tilde X}_3}\gtrsim 2m_X$ is not satisfied, and there is an overall phase space suppression in the cross section, because the phase space factors become
\bea
\bigg(1-\frac{(m_{{\tilde X}_3}\pm m_{h_{Q_5}})^2}{4m_X^2}\bigg)^{1/2}\simeq \bigg(|\delta_{{\tilde X}_3}|\mp \frac{m_{h_{Q_5}}}{m_X}\bigg)^{1/2},
\eea
with $m^2_{{\tilde X}_3}=4m^2_X(1-|\delta_{{\tilde X}_3}|)$ and $|\delta_{{\tilde X}_3}|> m_{h_{Q_5}}/m_X$.
So, we regard the  $X_+ X_-\rightarrow {\tilde X}_3 h_{Q_5}$ channel as being suppressed.

For completeness, we also list the cross sections for other DM annihilations into the dark scalars coming from the quintuplet Higgs. 
For $m_{h^{(4)}},m_{h^{(3)}}<m_X$,  the additional resonant annihilation channels, $X_+ X_-\rightarrow h^{(4)}(h^{(4)})^*$, $h^{(3)}(h^{(3)})^*$, are open. Then, near the resonances,  the corresponding annihilation cross sections are approximated by 
\begin{align}
(\sigma v_{\rm rel})_{X_+X_-\rightarrow  h^{(4)}(h^{(4)})^*}&= \frac{4}{9\pi}g_X^2 m_X^2 \bigg(1-\frac{m_{h^{(4)}}^2}{m_X^2}\bigg)^{3/2} v^2_{\rm rel} \\
&\times\left|\frac{\cos\theta'_X (g_X\cos\theta'_X -g_{Z'}\sin\theta'_X) }{s-m_{\tilde{X}_3}^2+i m_{\tilde{X}_3} \Gamma_{\tilde{X}_3}}+\frac{\sin\theta'_X (g_X\sin\theta'_X +g_{Z'}\cos\theta'_X)}{s-m_{\tilde{Z}'}^2+im_{\tilde{Z}'} \Gamma_{{\tilde Z}'} }  \right|^2, \nonumber
\end{align}
and
\begin{align}
(\sigma v_{\rm rel})_{X_+X_-\rightarrow  h^{(3)}(h^{(3)})^*}&= \frac{1}{9\pi}\cos^2\theta'_X g_X^2 m_X^2 \bigg(1-\frac{m_{h^{(3)}}^2}{m_X^2}\bigg)^{3/2} v^2_{\rm rel}  \\
&\times\left|\frac{\cos\theta'_X (g_X\cos\theta'_X -2g_{Z'}\sin\theta'_X) }{s-m_{\tilde{X}_3}^2+i m_{\tilde{X}_3} \Gamma_{\tilde{X}_3}}+\frac{\sin\theta'_X (g_X\sin\theta'_X +2g_{Z'}\cos\theta'_X)}{s-m_{\tilde{Z}'}^2+im_{\tilde{Z}'} \Gamma_{{\tilde Z}'} }  \right|^2.\nonumber
\end{align}
Here, we took the gauge kinetic mixing to $|\xi|\ll 1$. 
Near the resonance of ${\tilde X}_3$ with $m_{{\tilde X}_3}\simeq 2m_X$, the annihilation cross sections become approximated to
\bea
(\sigma v_{\rm rel})_{X_+X_-\rightarrow  h^{(4)}(h^{(4)})^*}&\simeq& \frac{4}{9\pi}\cos^2\theta'_X g_X^2 m_X^2 \bigg(1-\frac{m_{h^{(4)}}^2}{m_X^2}\bigg)^{3/2} v^2_{\rm rel} \nonumber \\
&&\quad\times  \frac{(g_X\cos\theta'_X -g_{Z'}\sin\theta'_X)^2}{\big(s-m_{\tilde{X}_3}^2\big)^2+m^2_{\tilde{X}_3} \Gamma^2_{\tilde{X}_3} },
\eea
and 
\bea
(\sigma v_{\rm rel})_{X_+X_-\rightarrow  h^{(3)}(h^{(3)})^*}&\simeq& \frac{1}{9\pi}\cos^2\theta'_X g_X^2 m_X^2 \bigg(1-\frac{m_{h^{(3)}}^2}{m_X^2}\bigg)^{3/2} v^2_{\rm rel}\times \nonumber \\
&&\quad\times  \frac{(g_X\cos\theta'_X -2g_{Z'}\sin\theta'_X)^2}{\big(s-m_{\tilde{X}_3}^2\big)^2+m^2_{\tilde{X}_3} \Gamma^2_{\tilde{X}_3} },
\eea
respectively. We note that if either the above resonant channels are open, at least, dark-charged scalars, $h^{(2)}, h^{(3)}$, would be also stable, due to the mass hierarchy, $m_X>m_{h^{(4)}}>m_{h^{(3)}}>m_{h^{(2)}}$, and the dark charge conservation, so we would need to deal with multi-component dark matter, composed of  $X_\pm$ and dark-charged scalars.

We also note that there are extra contributions to $X_+ X_-\rightarrow h^{(4)}(h^{(4)})^*$ and $h^{(3)}(h^{(3)})^*$ from the contact interactions and the $t$-channels, and there are $s$-channel annihilation channels such as $X_+ X_-\rightarrow h^{(2)}(h^{(2)})^*$, $X_+X_+\to (h^{(2)})^*h^{(4)}$ and its complex conjugate, and  $X_- X_-\to h^{(2)} h_{Q_5}$ due to the spontaneous breaking of the dark isospin.

\subsection{Boltzmann equations}

For $m_{h^{(4)}}<m_X$, we need to consider the Boltzmann equations for the number densities for $X_\pm$ and $h^{(i)}$ with $i=2,3,4$. In this case, for $CP$ conserving interactions of dark matter, we take $n_{X_+} = n_{X_-}$ and $n_{h^{(i)}}=n_{(h^{(i)})^*}$, with $i=2,3,4$, so the total number density for $X_\pm$, $n_X=n_{X_+}+n_{X_-}$, and the total number density for dark-charged scalars, $n_i=n_{h^{(i)}}+n_{(h^{(i)})^*}$, are governed by the following Boltzmann equations for the dark $U(1)_{Z'}$ with a gauge kinetic mixing,
\bea
\dot{n}_X + 3H n_X  &=& -\langle \sigma v_{\rm rel} \rangle_{X,1}\, (n_X^2 - n_{X,{\rm eq}}^2) -\langle \sigma v_{\rm rel} \rangle_{X,2}\, (n_X^2 - n_{X,{\rm eq}} n_2 ) \nonumber \\
&&-\sum_{i=2,3,4}\langle \sigma v_{\rm rel} \rangle_{X,ii}\, (n_X^2 - n_i^2)-\langle \sigma v_{\rm rel} \rangle_{X,24}\, (n_X^2 - n_2 n_4), \label{Boltz-nx} 
\eea
\bea
\dot{n}_2 + 3H n_2&=&  -\langle \sigma v_{\rm rel} \rangle_{h^{(2)},1}\, (n_2^2-n_{2,{\rm eq}}^2), 
\eea
\bea
\dot{n}_3 + 3H n_3&=& -\langle \sigma v_{\rm rel} \rangle_{h^{(3)},1}\, (n_3^2-n_{3,{\rm eq}}^2) -\langle \sigma v_{\rm rel} \rangle_{h^{(3)},2}\, (n_3^2-n_2^2), 
\eea
\bea
\dot{n}_4 + 3H n_4&=& -\langle \sigma v_{\rm rel} \rangle_{h^{(4)},1}\, (n_4^2-n_{4,{\rm eq}}^2) -\langle \sigma v_{\rm rel} \rangle_{h^{(4)},2}\, (n_4^2-n_2^2) \nonumber \\
&&-\langle \sigma v_{\rm rel} \rangle_{h^{(4)},3}\, (n_4^2-n_3^2),
\eea
where
\bea
\langle \sigma v_{\rm rel} \rangle_{X,1} &\equiv&\frac{1}{2}\Big(\langle \sigma v_{\rm rel} \rangle_{X_+X_-\rightarrow f{\bar f}}+\langle \sigma v_{\rm rel} \rangle_{X_+X_-\rightarrow W^+W^-,hZ}+\langle\sigma v_{\rm rel}\rangle_{X_+X_-\rightarrow  {\tilde X}_3 h_{Q_5}} \nonumber \\
&&+\langle\sigma v_{\rm rel}\rangle_{X_+X_-\rightarrow  {\tilde X}_3  {\tilde X}_3}  +\langle\sigma v_{\rm rel}\rangle_{X_+X_-\to h_{Q_5}h_{Q_5}} \nonumber \\
&&+\langle\sigma v_{\rm rel}\rangle_{X_+X_-\rightarrow  {\tilde Z}'  {\tilde Z}'} + \langle\sigma v_{\rm rel}\rangle_{X_+X_-\rightarrow  {\tilde Z}' s}\Big), \\
\langle \sigma v_{\rm rel} \rangle_{X,2}&\equiv&\langle\sigma v_{\rm rel}\rangle_{X_+X_+\to h^{(2)} h_{Q_5}}, \\
\langle \sigma v_{\rm rel} \rangle_{X,ii} &\equiv&\frac{1}{2} \langle\sigma v_{\rm rel}\rangle_{X_+X_-\rightarrow  h^{(i)}(h^{(i)})^*}, \\
\langle \sigma v_{\rm rel} \rangle_{X,24} &\equiv& \langle\sigma v_{\rm rel}\rangle_{X_+X_+\to (h^{(2)})^* (h^{(4)})}, \\
\langle \sigma v_{\rm rel} \rangle_{h^{(i)},1}&\equiv &\frac{1}{2}\langle\sigma v_{\rm rel}\rangle_{h^{(i)}(h^{(i)})^*\to h_{Q_5}h_{Q_5}}, \\
\langle \sigma v_{\rm rel} \rangle_{h^{(3)},2} &\equiv &\frac{1}{2} \langle\sigma v_{\rm rel}\rangle_{h^{(3)}(h^{(3)})^*\to h^{(2)}(h^{(2)})^*}, \\
\langle \sigma v_{\rm rel} \rangle_{h^{(4)},2} &\equiv &\frac{1}{2} \langle\sigma v_{\rm rel}\rangle_{h^{(4)}(h^{(4)})^*\to h^{(2)}(h^{(2)})^*}, \\
\langle \sigma v_{\rm rel} \rangle_{h^{(4)},3} &\equiv &\frac{1}{2} \langle\sigma v_{\rm rel}\rangle_{h^{(4)}(h^{(4)})^*\to h^{(3)}(h^{(3)})^*}.
\eea
Here, $\langle\sigma v_{\rm rel}\rangle_{X_+X_-\to h^{(2)}(h^{(2)})^*}$ contains only $Z'$ in the $s$-channel resonance, while $\langle\sigma v_{\rm rel}\rangle_{X_+X_-\rightarrow  {\tilde X}_3  {\tilde X}_3}$, $\langle\sigma v_{\rm rel}\rangle_{X_+X_-\to h_{Q_5}h_{Q_5}} $,  $\langle\sigma v_{\rm rel}\rangle_{X_+X_+\to (h^{(2)})^* h^{(4)}, \, h^{(2)} h_{Q_5}}$, are the non-resonant contributions to the total annihilation cross section. The annihilation channels for $h^{(i)}$ have ${\tilde X}_3$ or ${\tilde Z}'$ resonances in the $s$-channels, but they are not enhanced due to the mass differences from $X_\pm$.
We  assumed that $ {\tilde X}_3, h_{Q_5}$ are in thermal equilibrium during the freeze-out, and the additional annihilation channels involving ${\tilde Z}'$ also can contribute with ${\tilde X}_3$ being replaced ${\tilde Z}'$,  if $g_{Z'}$ is sizable.

We note that for $U(1)_{B-L}$ or  $U(1)_{L_\mu-L_\tau}$ without a gauge kinetic mixing, there is no $WW$ or $hZ$ channel in $\langle \sigma v_{\rm rel} \rangle_{X,1}$. All the rest for the dark sector annihilations are the same as the dark $U(1)_{Z'}$ case with a gauge kinetic mixing.

In general, the total abundance for dark matter is given by
\bea
\Omega_{\rm DM} h^2=2.745\times 10^8\,{\rm GeV}^{-1} \bigg( m_X Y_X+ \sum_{i=2,3,4} m_i Y_i\bigg),
\eea
with $Y_X=n_X/s$ and $Y_i=n_i/s (i=2,3,4)$.

For $m_{h^{(4)}}>m_X>m_{h^{(3)}}$, we have to consider the Boltzmann equations only  for $n_X$ and $n_2, n_3$. For $m_{h^{(4)}}>m_{h^{(3)}}>m_X>m_{h^{(2)}}$, we have to keep the Boltzmann equations only for $n_X$ and $n_2$. Finally, for $m_X<m_{h^{(2)}}$, it is sufficient to consider the Boltzmann equation for $n_X$.

In the following discussion, we focus on the case with decoupled dark Higgs scalars other than $h_{Q_5}$ and ignore $X_+X_-\rightarrow  {\tilde X}_3 h_{Q_5}$ due to the phase space suppression and $X_+X_-\to hZ$ due to a small coupling for $h-Z-{\tilde X}_3$.  Then, for the dark $U(1)_{Z'}$ case, we only have to consider the Boltzmann equation for $n_X$ from eq.~(\ref{Boltz-nx}) as
\bea
\dot{n}_X + 3H n_X  &=& -\langle \sigma v_{\rm rel} \rangle_{X,1}\, (n_X^2 - n_{X,{\rm eq}}^2),
\eea
with 
\bea
\langle \sigma v_{\rm rel} \rangle_{X,1} &\equiv&\frac{1}{2}\Big(\langle \sigma v_{\rm rel} \rangle_{X_+X_-\rightarrow f{\bar f}}+\langle \sigma v_{\rm rel} \rangle_{X_+X_-\rightarrow W^+W^-} +\langle\sigma v_{\rm rel}\rangle_{X_+X_-\to h_{Q_5}h_{Q_5}} \nonumber \\
&&+\langle\sigma v_{\rm rel}\rangle_{X_+X_-\rightarrow  {\tilde Z}'  {\tilde Z}'} + \langle\sigma v_{\rm rel}\rangle_{X_+X_-\rightarrow  {\tilde Z}' s}\Big)
\eea
For  $U(1)_{L_\mu-L_\tau}$ without a gauge kinetic mixing, we only have to consider $X_+X_-\rightarrow f{\bar f}$ channels with $f=\mu,\tau,\nu_\mu,\nu_\tau$, and there is no $W^+W^-$ channel. For $U(1)_{B-L}$ without a gauge kinetic mixing,  we need to add  the $X_+X_-\rightarrow \nu{\bar \nu}$ channels, but there is no $W^+W^-$ channel. 

\begin{figure}[!t]
\begin{center}
 \includegraphics[width=0.40\textwidth,clip]{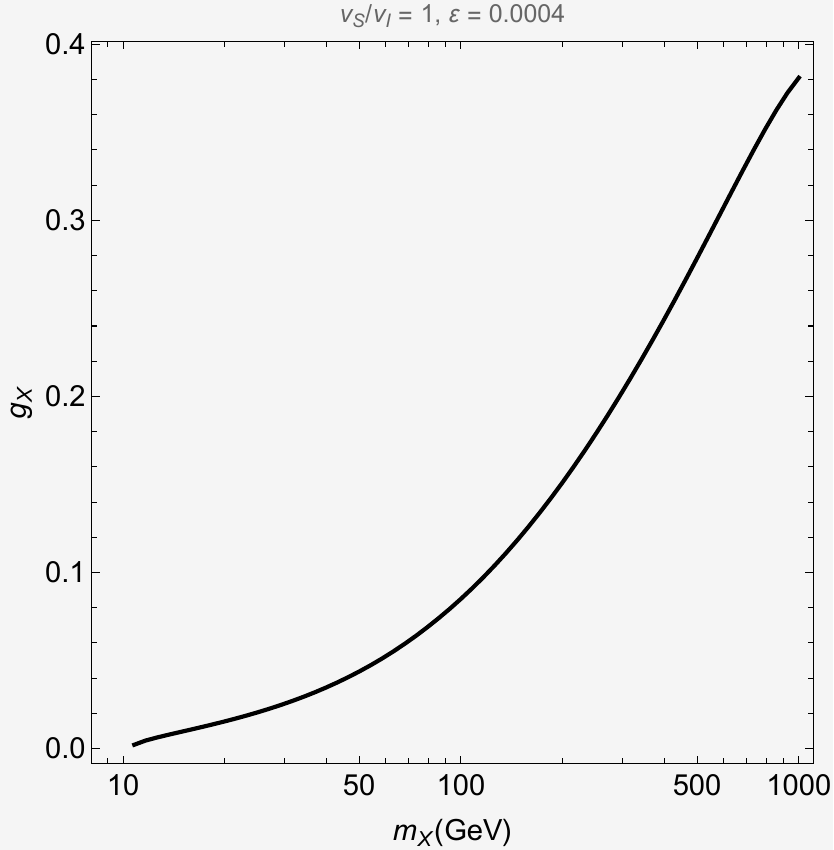} \,\,\,
  \includegraphics[width=0.40\textwidth,clip]{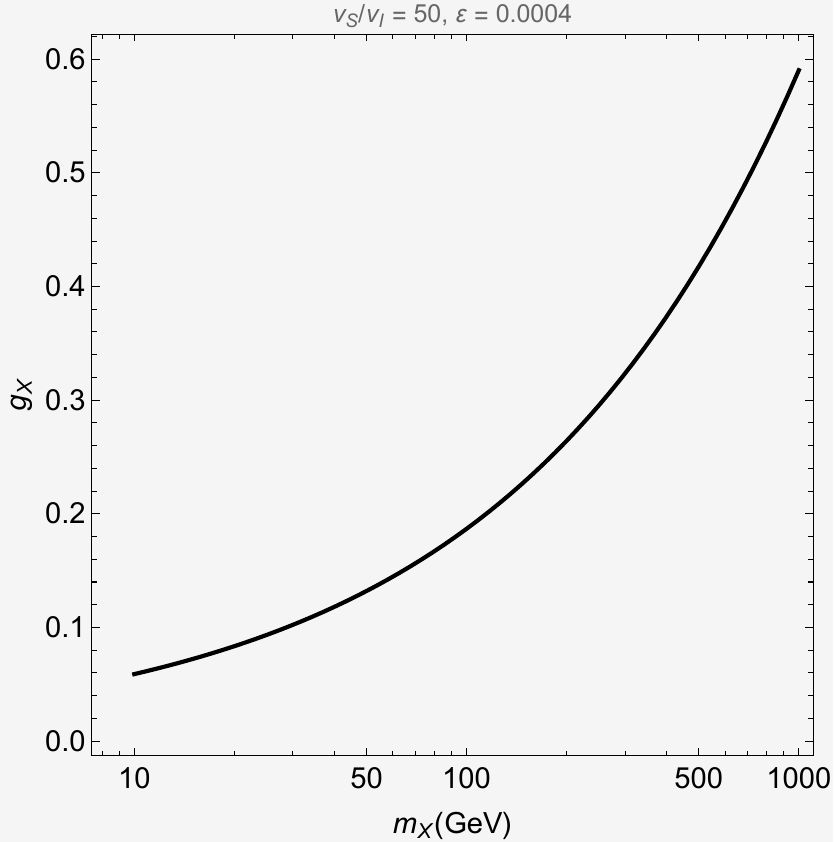}
 \end{center}
\caption{Model I (with gauge kinetic mixing): parameter space for $m_X$ vs $g_X$ satisfying the correct relic density. We chose  $v_S/v_I=1$ and $\sin\theta_X=0.1$ on left and $v_S/v_I=50$ and $\sin\theta_X=3.67\times 10^{-4}$.  We took $\varepsilon=4\times 10^{-4}$ in both plots.}
\label{fig:relic}
\end{figure}

In Fig.~\ref{fig:relic}, we depict the parameter for $m_X$ vs $g_X$ satisfying the correct relic density as well as the direct detection bound in Model I (with gauge kinetic mixing). We took $v_S/v_I=1$, $\sin\theta_X=0.1$ in the left plot and $v_S/v_I=50$, $\sin\theta_X=3.67\times 10^{-4}$ in the right plot, while $\varepsilon=4\times 10^{-4}$ in both plots.

\subsection{Averaged annihilation cross sections}

We take the general form of the resonant cross section for dark matter annihilating into a $Y Y'$ pair in the following \cite{average},
\bea
(\sigma v)_R&=&\frac{32\pi}{m^2_R\beta_X} \frac{\gamma^2_R}{(\delta_R-\eta)^2+\gamma^2_R}\, {\rm Br}(R\to X_+ X_-) \,{\rm Br}(R\to Y Y') \nonumber \\
&\equiv & \sum_{l=0}^\infty\frac{b_l}{l!}\,\eta^l  \frac{\gamma^2_R}{(\delta_R-\eta)^2+\gamma^2_R}
\eea
where $R= \tilde{X}_3, \tilde{Z}'$, $YY'=f {\bar f}, h^{(3)}(h^{(3)})^*, h^{(4)}(h^{(4)})^*, {\tilde X}_3 h_{Q_5}$, and $\beta_X$ is the DM velocity, $\eta\equiv \frac{1}{4}v^2_{\rm rel}$, $\delta_R\equiv \frac{m^2_R-4m^2_X}{4m^2_X}$, and $\gamma_R\equiv \frac{m_R\Gamma_R}{4m^2_X}$.

In our model, there is an overall velocity suppression for the $s$-channel annihilations with ${\tilde X}_3$ exchanges, so  the corresponding annihilation cross sections start with $p$-wave ($l=1$). Moreover, $\delta_R=(m^2_{{\tilde X}_3}-4m^2_X)/(4m^2_X)\simeq \tan^2\theta_X$ for a small dark Weinberg angle from eq.~(\ref{resmass}) with $I=2$.
In this case, the resonance condition $\delta_R=\eta_{\rm gal}$  in MW becomes $ |\tan\theta_X|\simeq  \frac{1}{2}v_{\rm rel}\simeq 3.7\times 10^{-4}$ for $v_{\rm rel}=220\,{\rm km/s}$. Then, as compared to the freeze-out with $v_{{\rm rel, FO}}=\sqrt{\frac{12}{x}}\simeq 0.7-0.8$, the enhancement factor due the resonance in MW is given by $(\eta^2_{\rm FO}+\gamma^2_R)/\gamma^2_R\simeq \eta^2_{\rm FO}/\gamma^2_R$ for $\gamma_R\ll \eta_{\rm FO} \simeq 0.12-0.16$.  Even for the off-resonance in MW, for $ \eta_{\rm gal}\ll \delta_R\ll  \eta_{\rm FO}$ and $\gamma_R\lesssim \eta_{\rm FO}$, the enhancement factor due the resonance in MW is given by $\eta^2_{\rm FO}/(\delta^2_R+\gamma^2_R)\simeq \eta^2_{\rm FO}/{\rm max}(\delta^2_R,\gamma^2_R)$. 

In the limit of Maxwell-Boltzmann distribution for dark matter during the freeze-out, the thermal average for the resonant annihilation cross section is given by 
\bea
\langle\sigma v\rangle_R= \frac{\int^\infty_0 d\eta \, \eta^{\frac{1}{2}}\, e^{-x\eta} \, (\sigma v)_R}{\int^\infty_0 d\eta \, \eta^{\frac{1}{2}}\, e^{-x\eta}},
\eea
resulting in
\bea
\langle\sigma v\rangle_R =2x^{3/2}\sqrt{\pi}\gamma_R\sum_{l=0 }^\infty\frac{b_l}{l!}\, (-1)^l \frac{\partial^l}{\partial x^l}\, F_0(z_R,x) \label{wimp2}
\eea
where $z_R\equiv \delta_R+i\gamma_R$ and
the generating integral is given by
\bea
F_0 (z_R;x)&=& {\rm Re}\bigg[\frac{i}{\pi}\int^\infty_0 \frac{\eta^{1/2} e^{-x \eta}\, d\eta}{z_R-\eta} \bigg] \nonumber \\
&=&{\rm Re}\Big[z^{1/2}_R e^{-x z_R} {\rm Erfc}(-ix^{1/2} z^{1/2}_R) \Big],
\eea
Here, the complementary error function is given by 
\be
{\rm Erfc}(a) \equiv \frac{2}{\sqrt{\pi}} \int^\infty_a e^{-t^2}\, dt. 
\ee
We note that $x=m_X/T$ for thermal dark matter in the early Universe, while $x=4/v^2_0$ for dark matter in the galaxy halo as will be discussed in more detail in the next section where the averaged velocity is given by $\langle v\rangle= \frac{2}{\sqrt{\pi}}\,v_0$ and the upper limit of the velocity integral is constrained to be below the escape velocity, $v_{\rm esc}$.

Taking the narrow width approximation with $\gamma_R\ll 1$, we can approximate by $F_0(z_R;x)\approx \delta^{1/2}_R e^{-x \delta_R}\theta(\delta_R)$ with $\theta(\delta_R)=1$ for $\delta_R>0$ and $\theta(\delta_R)=0$ for $\delta_R<0$. As a result, the thermal averaged cross section becomes
\bea
\langle\sigma v\rangle_R\approx 2\sqrt{\pi} \gamma_R\, \delta^{1/2}_R x^{3/2} e^{-x\delta_R} \theta(\delta_R) \sum_{l=0 }^\infty\frac{b_l}{l!}\,\delta^l_R.  \label{wimp3}
\eea

In general, there can be multiple resonances in the $s$-channel processes for DM annihilation.
In our model, both ${\tilde X}'_3$ and ${\tilde Z}'$ contribute to  the $s$-channel processes as discussed in the previous section.
Thus, in our work, we take into account both resonances for the thermal average following a similar step as described above.

\begin{figure}[!t]
\begin{center}
 \includegraphics[width=0.40\textwidth,clip]{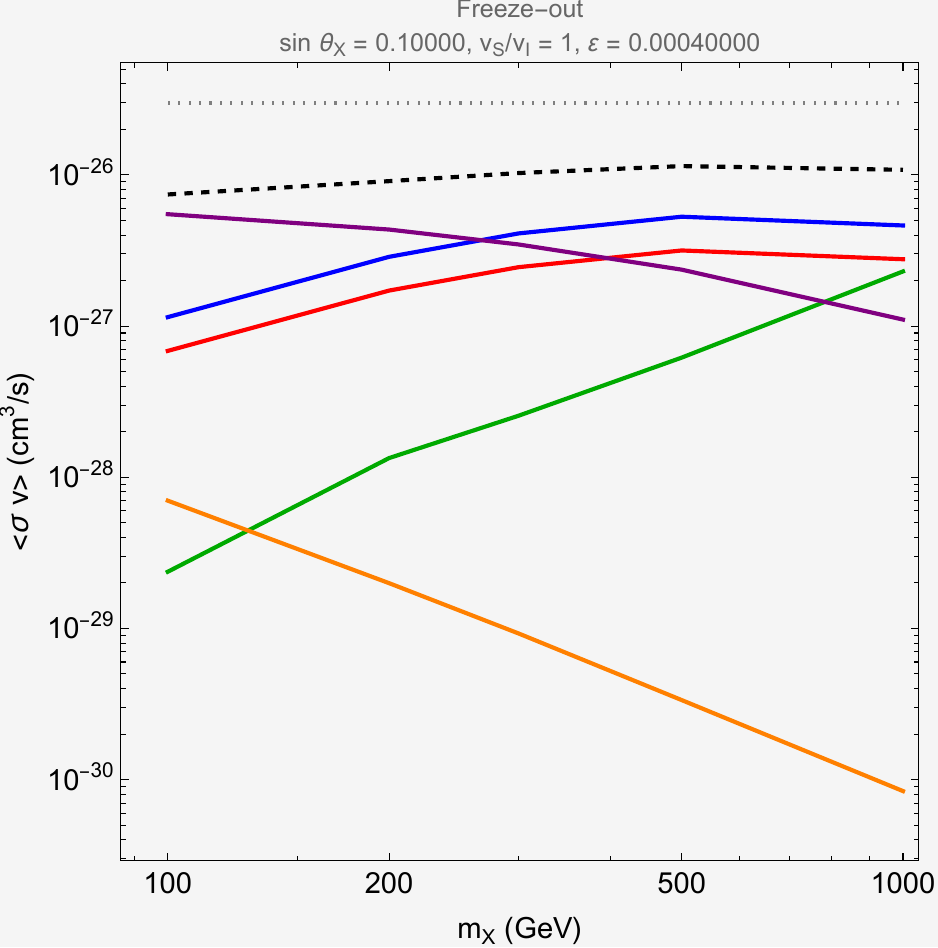} \,\,\,\,
  \includegraphics[width=0.40\textwidth,clip]{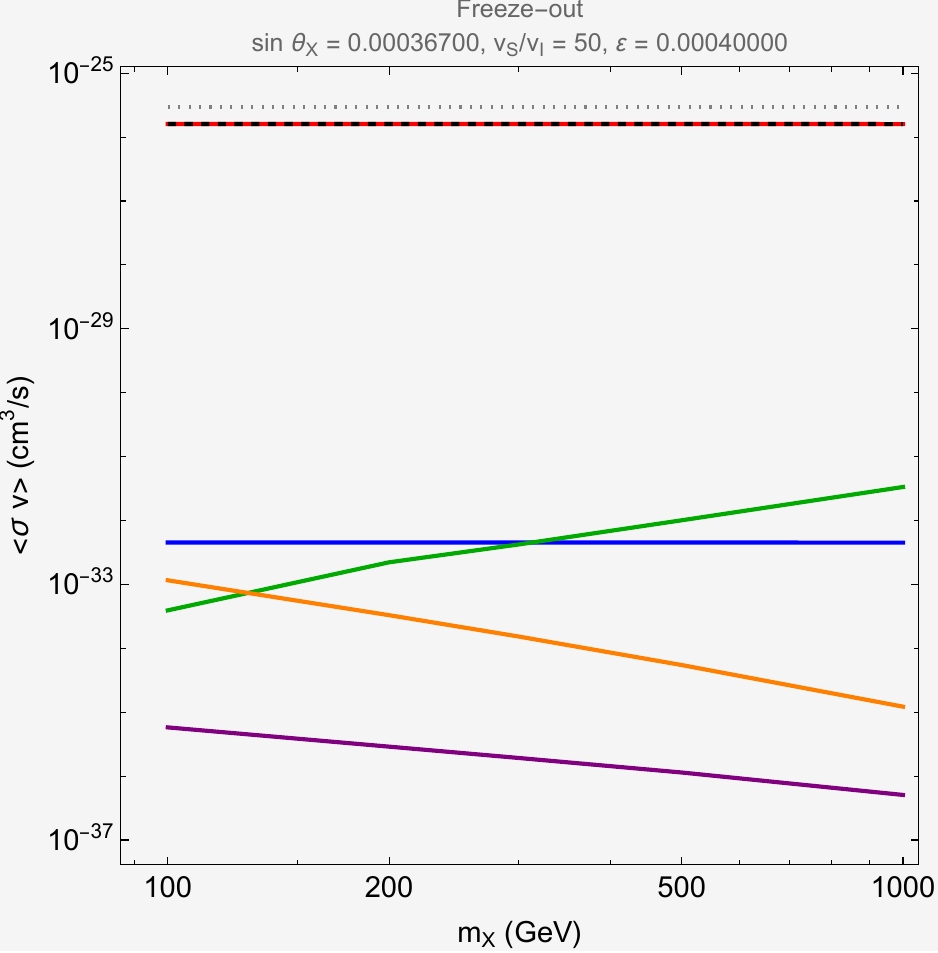}
 \end{center}
\caption{Model I (with gauge kinetic mixing): averaged annihilation cross sections for dark matter at freeze-out for two benchmark points, being consistent with the correct relic density. DM annihilation cross sections for $X_+X_-\to h_{Q_5}h_{Q_5}$, ${\tilde Z}'{\tilde Z}', WW, f{\bar f}$ and ${\tilde Z}'s$ are shown in red, blue, green, orange and purple lines, respectively. We took $g_X=0.3$ and  $m_{h_{Q_5}}=0.3 m_X$ for both plots.  The dashed line corresponds to the total cross section and the dotted line is the typical thermal cross section, $3\times 10^{-26}\,{\rm cm^3/s}$.}
\label{fig:ann1}
\end{figure}

\begin{figure}[!t]
\begin{center}
 \includegraphics[width=0.40\textwidth,clip]{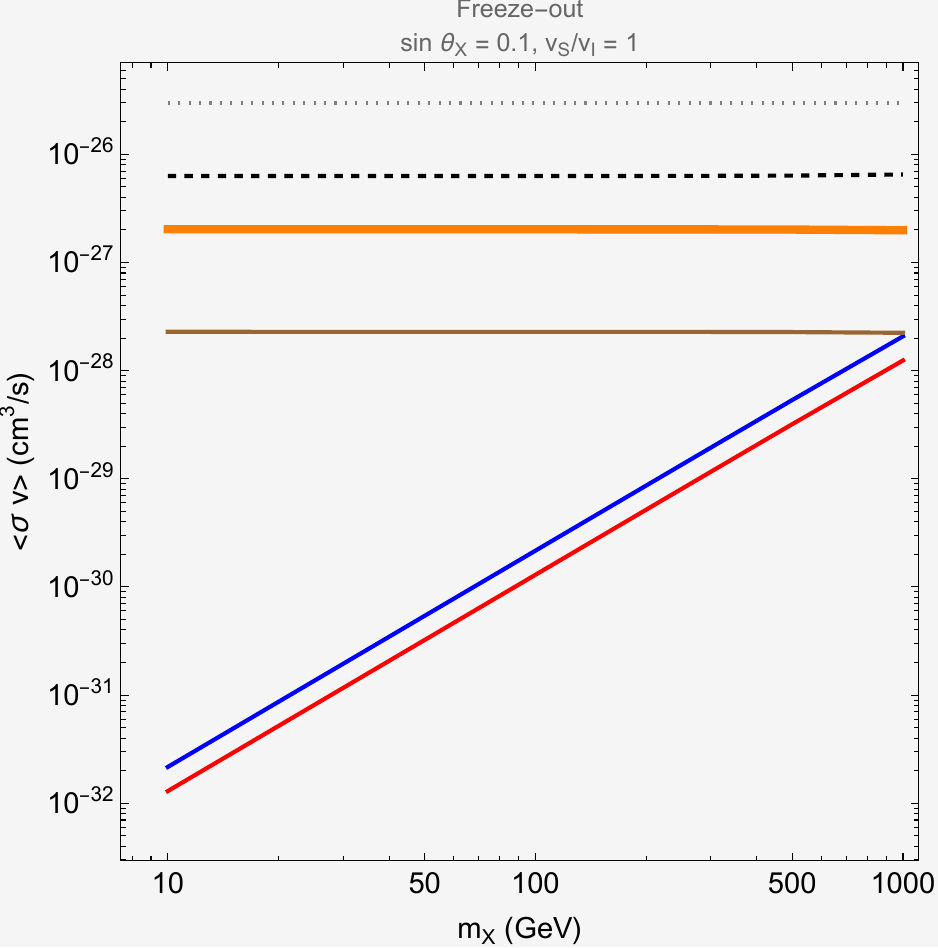} \,\,\,\,
  \includegraphics[width=0.40\textwidth,clip]{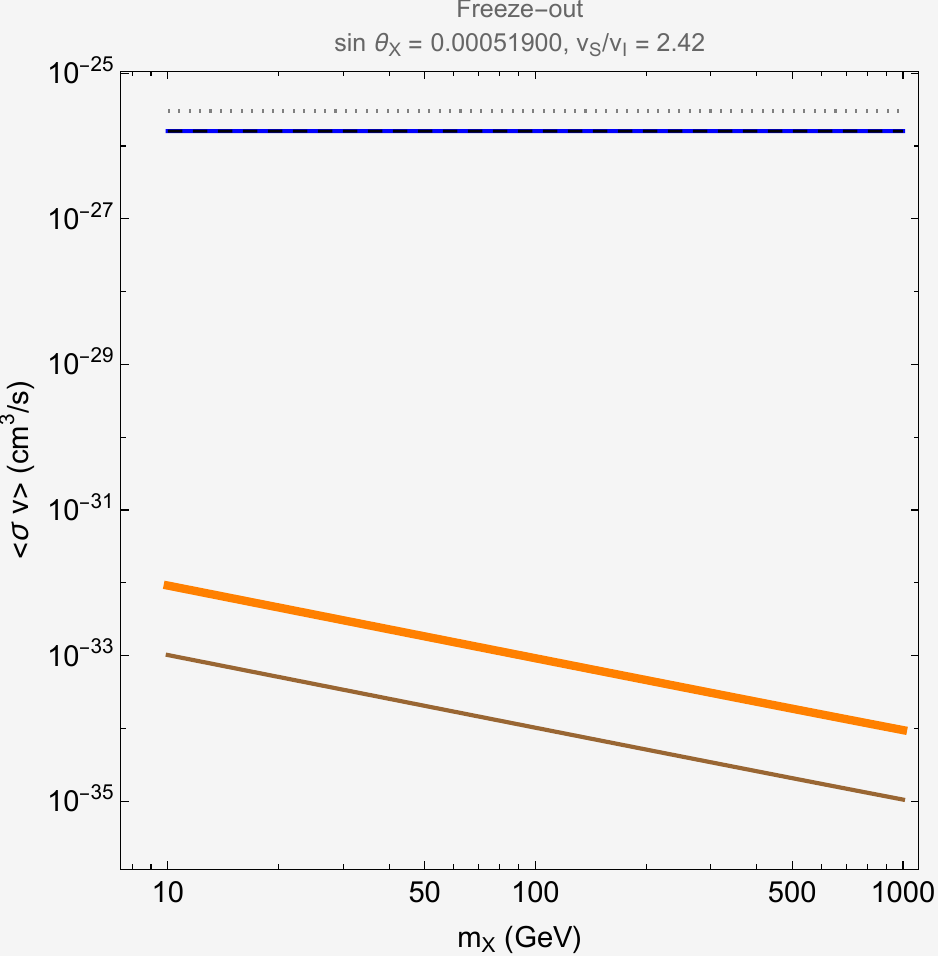}
 \end{center}
\caption{Model III (with $U(1)_{L_\mu-L_\tau}$): averaged annihilation cross sections for dark matter at freeze-out for two benchmark points, being consistent with the correct relic density. DM annihilation cross sections for $X_+X_-\to h_{Q_5}h_{Q_5}$, ${\tilde Z}'{\tilde Z}'$, ($\mu{\bar\mu}, \tau{\bar\tau}, \nu_\mu{\bar\nu}_\mu+ \nu_\tau{\bar\nu}_\tau$) and ${\tilde Z}'s$ are shown in red, blue, orange, brown lines, respectively. We took $g_X=0.248$,  $m_{h_{Q_5}}=0.3 m_X$ on left, $g_X=0.053$, $m_{h_{Q_5}}=1.5m_X$ on right, and $m_s=0.5 m_X$ for both plots.  The dashed line corresponds to the total cross section and the dotted line is the typical thermal cross section, $3\times 10^{-26}\,{\rm cm^3/s}$.}
\label{fig:ann2}
\end{figure}

In Figs.~\ref{fig:ann1} and \ref{fig:ann2}, imposing the correct relic density at present, we show the averaged annihilation cross sections for dark matter at freeze-out for two benchmark points in either Model I (with gauge kinetic mixing) or Model III (with $U(1)_{L_\mu-L_\tau}$), respectively. 
In Fig.~\ref{fig:ann1}, we took $\sin\theta_X=0.1(3.67\times 10^{-4})$, $v_S/v_I=1(50)$ in the left(right) plots. 
In the left plot of Fig.~\ref{fig:ann1}, for the large mixing case, the DM annihilations into ${\tilde Z}'s, {\tilde Z'}{\tilde Z}'$ and $h_{Q_5} h_{Q_5}$, shown in purple, blue, red lines, dominate the freeze-out process, while the $p$-wave annihilations into $WW, f{\bar f}$, shown in green and orange lines, are subdominant. In the right plot of Fig.~\ref{fig:ann1}, for the small mixing case, we find that $h_{Q_5} h_{Q_5}$ is dominant during the freeze-out while the rest of the annihilation cross sections are suppressed due to the small mixing angle.

In  Fig.~\ref{fig:ann2}, we took $\sin\theta_X=0.1(5.19\times 10^{-4})$, $v_S/v_I=1(2.42)$ in the left(right) plots. 
In the left plot of Fig.~\ref{fig:ann2}, for which the dark gauge boson mixing is large, the $p$-wave annihilations into the leptonic channels, ($\mu{\bar\mu}, \tau{\bar\tau}, \nu_\mu{\bar\nu}_\mu+ \nu_\tau{\bar\nu}_\tau$), ${\tilde Z}'s$, shown in orange and brown  lines, dominate the freeze-out process on the $s$-channel resonance, while the $s$-wave annihilations into ${\tilde Z'}{\tilde Z}'$ and $h_{Q_5} h_{Q_5}$, shown in blue and red lines, are subdominant. In the right plot of Fig.~\ref{fig:ann2}, for which the dark gauge boson mixing is small, we find that ${\tilde Z}'{\tilde Z}'$ and  $h_{Q_5} h_{Q_5}$, shown in the overlapping lines, are dominant during the freeze-out while the leptonic channels and ${\tilde Z}'s$ are suppressed off-resonance.

\section{Direct detection and halo constraints}

We consider the constraints from direct detection in our work and comment on the implications of the resonance-enhanced annihilations of dark matter for indirect detection and halo excess.

\subsection{Model I: The case with dark $U(1)_{Z'}$}

\subsubsection{Direct detection for dark matter}

In Model I, we consider the spin-independent elastic DM-nucleon scattering with ${\tilde Z}'$ or ${\tilde X}_3$ exchanges in the $t$-channels.
The effective DM-nucleon scattering cross section is given by
\bea
\sigma^{\rm SI}_{{\rm DM}-N}=\frac{1}{2}(\sigma^{\rm SI}_{X_+N} +\sigma^{\rm SI}_{X_-N} ), \quad N=p,n \label{DM-nucleon1}
\eea
where
\bea
\sigma^{\rm SI}_{X_\pm-p} = \frac{\mu^2_p}{4\pi}\, e^2\varepsilon^2 g^2_X \sin^2(2\theta_{X'}) \bigg|\frac{1}{m^2_{{\tilde Z}'}}-\frac{1}{m^2_{{\tilde X}_3}} \bigg|^2,
\eea
and $\sigma^{\rm SI}_{X_\pm-n} =0$. Thus, only the DM-proton scattering contributes to the DM-nucleus coherent scattering, so the effective DM-nucleon scattering cross section becomes $\sigma_N=(Z/A)^2\sigma^{\rm SI}_{{\rm DM}-N} $ for which we impose the direct detection bounds. Here,  $\mu_p=m_p m_X/(m_X+m_p)$ is the reduced mass for the DM-proton system, and $Z, A-Z$ are the numbers of protons and neutrons inside the nucleus, respectively. For instance, for $^{131}{\rm Xe}$, we have $Z=54$ and $A-Z=77$.
For $m_{{\tilde Z}'}\lesssim m_{{\tilde X}_3} $, the ${\tilde Z}'$ exchange gives rise to a dominant contribution to the direct detection.

\begin{figure}[!t]
\begin{center}
 \includegraphics[width=0.40\textwidth,clip]{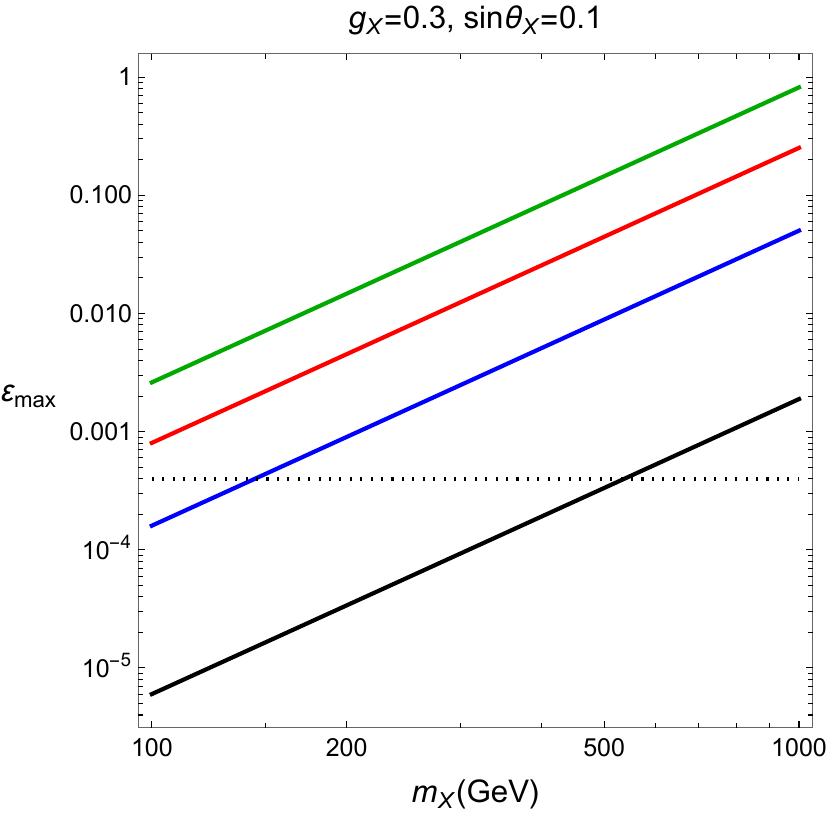} \,\,\,\,
  \includegraphics[width=0.40\textwidth,clip]{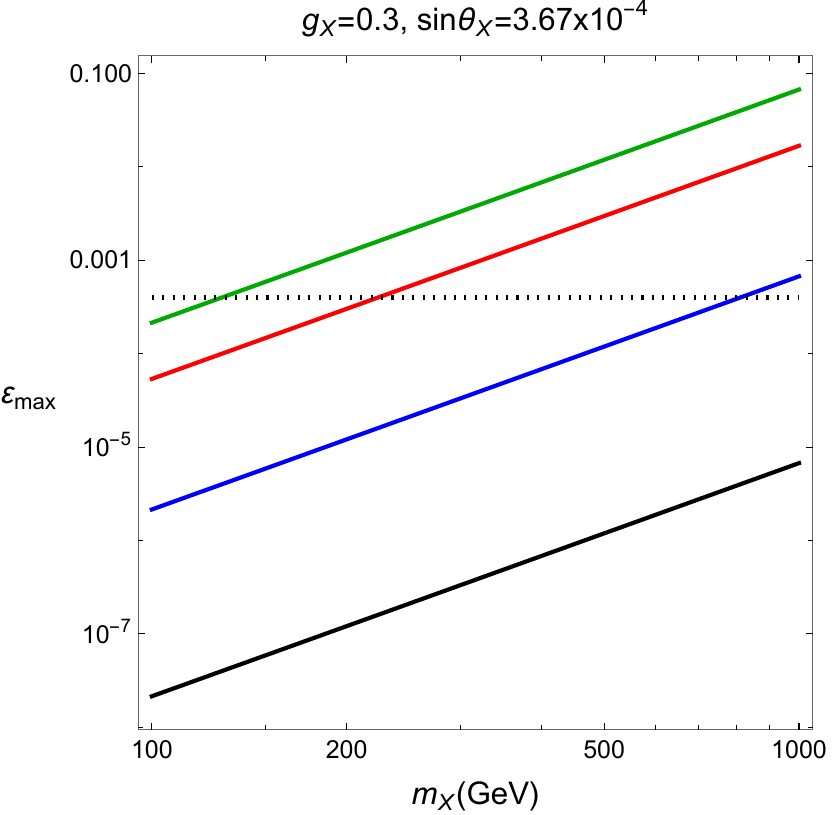} 
 \end{center}
\caption{(Left) Upper bounds on the gauge kinetic mixing from direct detection at LZ as a function of the DM mass in Model I. We chose $v_S/v_I=1, 10, 50, 100$ in black, blue, red and green lines, respectively, and took  $g_X=0.3$ and $\sin\theta_X=0.1$.   (Right) The same as the left plot, except  $\sin\theta_X=3.67\times 10^{-4}$ and $v_S/v_I=1, 5, 10, 50$ in the same order. The dashed line corresponds to the benchmark model with $\varepsilon=4\times 10^{-4}$. }
\label{fig:dd1}
\end{figure}

In Fig.~\ref{fig:dd1}, we show the LZ direct detection bounds on the gauge kinetic mixing as a function of the DM mass, depending on $v_S/v_I$ and $\sin\theta_X$. We took $v_S/v_I=1, 10, 50, 100(1,5,10,50)$ in black, blue, red and green lines, respectively, and $\sin\theta_X=0.1 (3.67\times 10^{-4})$, in the left(right) plot of Fig.~\ref{fig:dd1}. For comparison, we also overlay the benchmark point with $\varepsilon=4\times 10^{-4}$, which was taken in the previous sections. Therefore,  for  $v_S/v_I\gtrsim 7.6(136)$, the direct detection bounds are satisfied for $m_X\gtrsim 100\,{\rm GeV}$ in the left(right) plot of Fig.~\ref{fig:dd1}.

\subsubsection{Indirect detection and halo excess}

The NFW-$\rho^2$ fits \cite{haloexcess} show that in order to explain around  $20\, {\rm GeV}$ halo-like excess in the galactic diffuse emission by dark matter annihilation, we need $m_X=0.4-0.8\,{\rm TeV}$ and  $\langle \sigma v\rangle=(5-9)\times 10^{-25}\,{\rm cm^3/s}$  for $b{\bar b}$ and $W^+W^-$ channels, and $m_X=40-80\,{\rm GeV}$  and $\langle\sigma v\rangle=(7-9)\times 10^{-26}\,{\rm cm^3/s}$ for $\tau^+\tau^-$ channel.  The $b{\bar b}$ and $W^+W^-$ channels fit well with the halo spectrum
due to the broader annihilation spectra, but the $\tau^+\tau^-$ channel could not be ruled out due to the significant systematic uncertainties in the low-energy region \cite{haloexcess}. Typically, the necessary cross sections for the halo excess would be in tension with the upper bounds coming from dwarf spheroidal galaxies \cite{dwarf}, if the annihilation cross sections are dominated by $s$-wave.
 
In Model I with a dark $U(1)_{Z'}$, the resonant cross sections with a sufficient phase space such as $X_+ X_-\rightarrow f{\bar f},W^+W^-$ have the overall velocity suppression with $p$-wave, but they can be enhanced only near the DM velocity in our Milky Way to account for the halo excess. On the other hand,  the gamma-ray bounds from dwarf spheroidal galaxies \cite{dwarf} can be avoided, as there is no resonant enhancement at a smaller  DM velocity in dwarf spheroidal galaxies, as compared to the one in our Milky Way.

Moreover, $X_+X_-\to h_{Q_5} h_{Q_5}$ is $s$-wave but it is not a resonant channel. Here,
$h_{Q_5}$ decays mainly into a pair of SM fermions through the Higgs mixing, giving rise to indirect detection signals. But, we can take the $X_+X_-\to h_{Q_5} h_{Q_5}$ channel to be below the thermal cross section and compatible with indirect detection bounds while the other resonant cross sections are velocity-dependent and enhanced above the thermal cross section only near the DM velocity in our Milky Way.

Considering the dominant resonant annihilation channel, $X_+X_-\to W^+W^-$, for explaining the halo excess, we refer to  eq.~(\ref{WW}) for the annihilation cross section before the velocity average. 
As in the case for thermal freeze-out in Section 4.3, we can take the DM velocity average for the resonant annihilation in the MW galaxy by
\bea
\langle\sigma v\rangle_{WW,{\rm gal}}= \frac{\int^{v_{\rm esc}}_0 d\eta \, \eta^{\frac{1}{2}}\, e^{-y\eta} \,(\sigma v)_{WW}}{\int^{v_{\rm esc}}_0 d\eta \, \eta^{\frac{1}{2}}\, e^{-y\eta}}, \quad y=\frac{4}{v^2_0}.
\eea
Here, $v_0$ is the Sun's speed, which is taken to $v_0=220\,{\rm km/s}$, and  the upper limit of the velocity integral is constrained to be below the escape velocity, $v_{\rm esc}=544\,{\rm km/s}$. 
Then, following a similar step as in Section 4.3 and in the limit of $v_{\rm esc}\to \infty$, we get 
\bea
\langle\sigma v\rangle_{WW,{\rm gal}}= 2y^{3/2}\sqrt{\pi}\gamma_R\sum_{l=0 }^\infty\frac{b_l}{l!}\, (-1)^l \frac{\partial^l}{\partial y^l}\, F_0(z_R,y), 
\eea
with
\bea
b_1=\frac{e^2 \varepsilon^2 g_X^2\sin^2(2\theta'_X)}{144\pi m^4_W m^4_X \gamma_{{\tilde X}_3}}\Big(4m^6_X+19 m^2_W m^4_X-20 m^4_W m^2_X-3m^6_W\Big) \sqrt{1-\frac{m_W^2}{m_X^2}},
\eea
and $b_0=0$ and ignoring $b_l$ for $l\geq 2$.
As a result, in the narrow width approximation with $\gamma_{{\tilde X}_3}\ll 1$, the averaged annihilation cross section becomes
\bea
\langle\sigma v\rangle_{WW,{\rm gal}}\simeq 2\sqrt{\pi} \, b_1 \gamma_{{\tilde X}_3}\, (\delta_{{\tilde X}_3} \, y)^{3/2} e^{-y\, \delta_{{\tilde X}_3}} \theta(\delta_{{\tilde X}_3}).
\eea

\begin{figure}[!t]
\begin{center}
 \includegraphics[width=0.40\textwidth,clip]{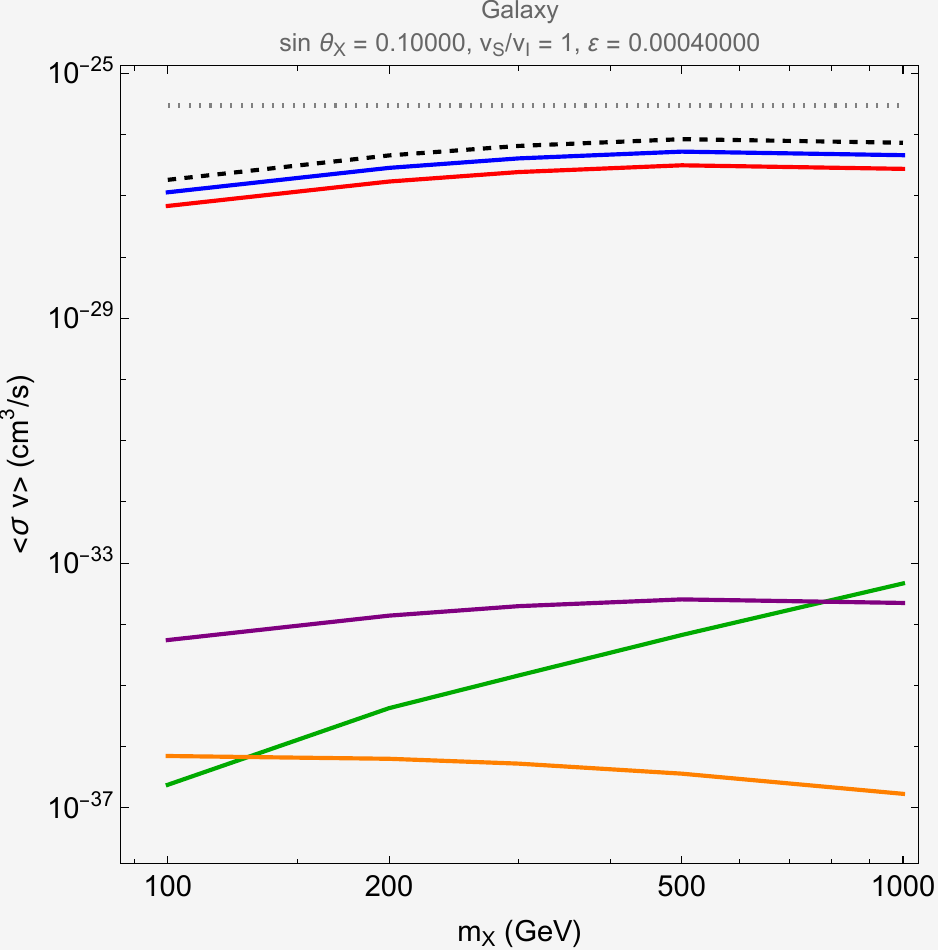} \,\,\,\,
  \includegraphics[width=0.40\textwidth,clip]{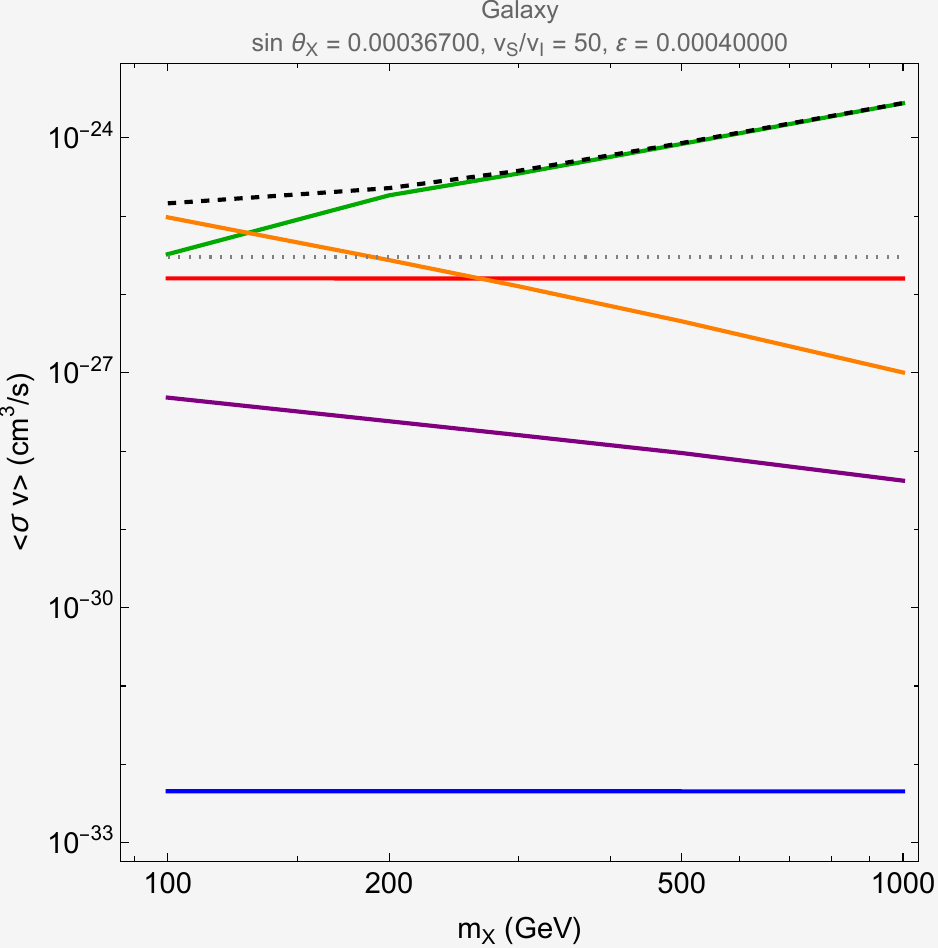}
 \end{center}
\caption{Model I (with gauge kinetic mixing): averaged annihilation cross sections for dark matter in MW for two benchmark points, being consistent with the correct relic density. DM annihilation cross sections for $X_+X_-\to WW$,  $f{\bar f}$, $h_{Q_5}h_{Q_5}$, ${\tilde Z}'s$, ${\tilde Z}'{\tilde Z}'$, are shown in green, orange, red, purple and blue lines, respectively. We took $g_X=0.3$, $m_{h_{Q_5}}=0.3 m_X$ and $m_s=0.5 m_X$ for both plots. The dashed line corresponds to the total cross section and the dotted line is the typical thermal cross section, $3\times 10^{-26}\,{\rm cm^3/s}$. }
\label{fig:galaxy-ann1}
\end{figure}

In Fig.~\ref{fig:galaxy-ann1}, we show the averaged annihilation cross sections for dark matter in MW for two benchmark models in Model I, satisfying the correct relic density and the direct detection bounds. As in Fig.~\ref{fig:ann1}, we took $\sin\theta_X=0.1(3.67\times 10^{-4})$ and $v_S/v_I=1(50)$ in the left(right) plot of Fig.~\ref{fig:galaxy-ann1} and $\varepsilon=4\times 10^{-4}$ in common. 

First, for the large mixing scenario, as compared to the left plot of  Fig.~\ref{fig:ann1}, we find that the ordering of the $s$-wave and $p$-wave annihilation cross sections are reversed in the left plot of Fig.~\ref{fig:galaxy-ann1}, as the $s$-channels being off-resonance in MW, so the $s$-wave channels, ${\tilde Z}'{\tilde Z}'$ and $h_{Q_5}h_{Q_5}$, are dominant in MW. 
In this case, the ${\tilde Z}'$ gauge coupling is $g_{Z'}=0.0302$ and  the ${\tilde Z}'$ mass varies by $m_{{\tilde Z}'}=10.1-101\,{\rm GeV}$ for $m_X=100-1000\,{\rm GeV}$, whereas $v_S$ varies by $v_S=333-3333\,{\rm GeV}$.

On the other hand, for the small mixing scenario, as compared to the right plot of  Fig.~\ref{fig:ann1}, the $p$-wave annihilation cross sections such as $WW, f{\bar f}$ channels, shown in green and orange lines, become dominant in MW,  in the right plot of Fig.~\ref{fig:galaxy-ann1}, and the $WW$ channel can exceed the thermal cross section by more than the order of magnitude.
Therefore, in Model I, we can explain the halo excess through the $WW$ channel by the $s$-channel resonance in the small mixing scenario. In this case, the ${\tilde Z}'$ gauge coupling is $g_{Z'}=1.1\times 10^{-4}$ and  the ${\tilde Z}'$ mass varies by $m_{{\tilde Z}'}=1.84-18.4\,{\rm GeV}$ for $m_X=100-1000\,{\rm GeV}$, whereas $v_S$ varies by $v_S=1.67\times 10^4-1.67\times 10^5\,{\rm GeV}$.

It is remarkable that in both large and small mixing scenarios, the ${\tilde Z}'$ mass is below about $100\,{\rm GeV}$, being consistent with the bounds from low-mass resonance searches with dileptons \cite{low-dilepton} or dijets \cite{low-dijet} at the LHC.

\begin{figure}[!t]
\begin{center}
 \includegraphics[width=0.43\textwidth,clip]{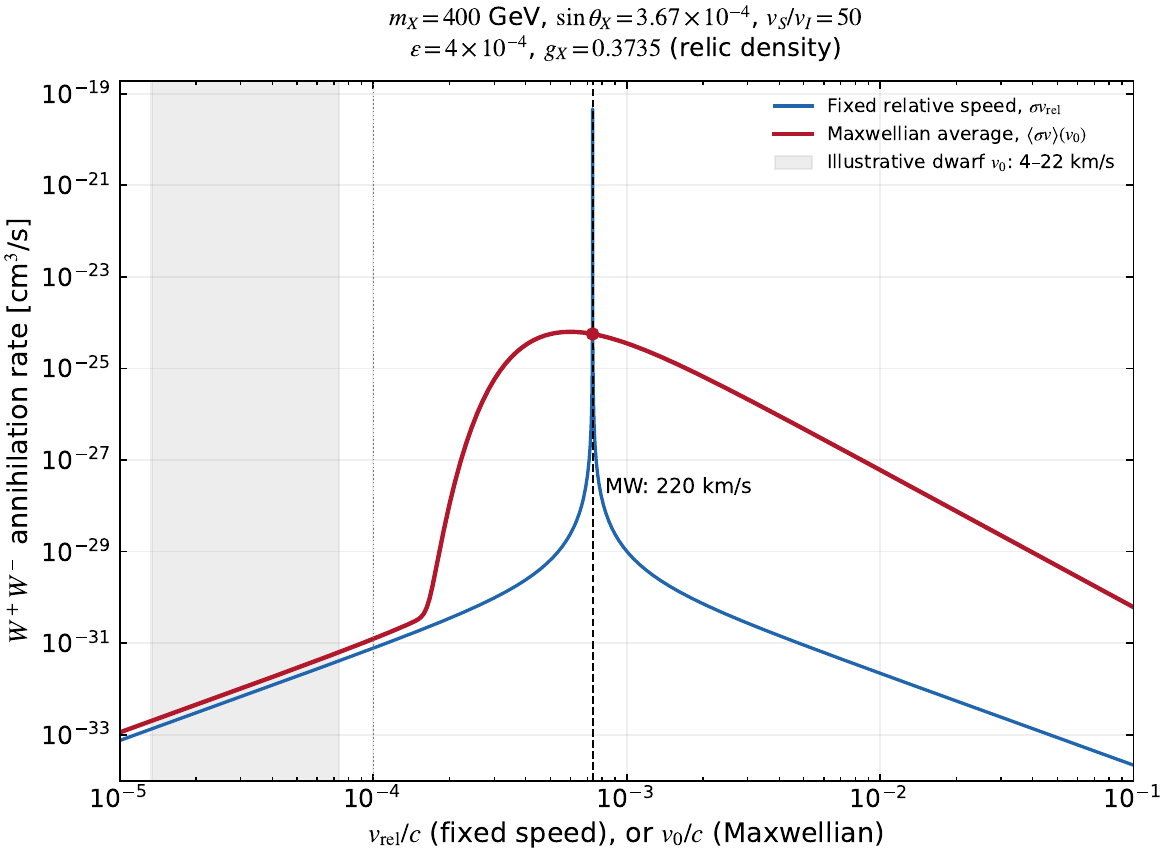} \,\,\,\,
  \includegraphics[width=0.43\textwidth,clip]{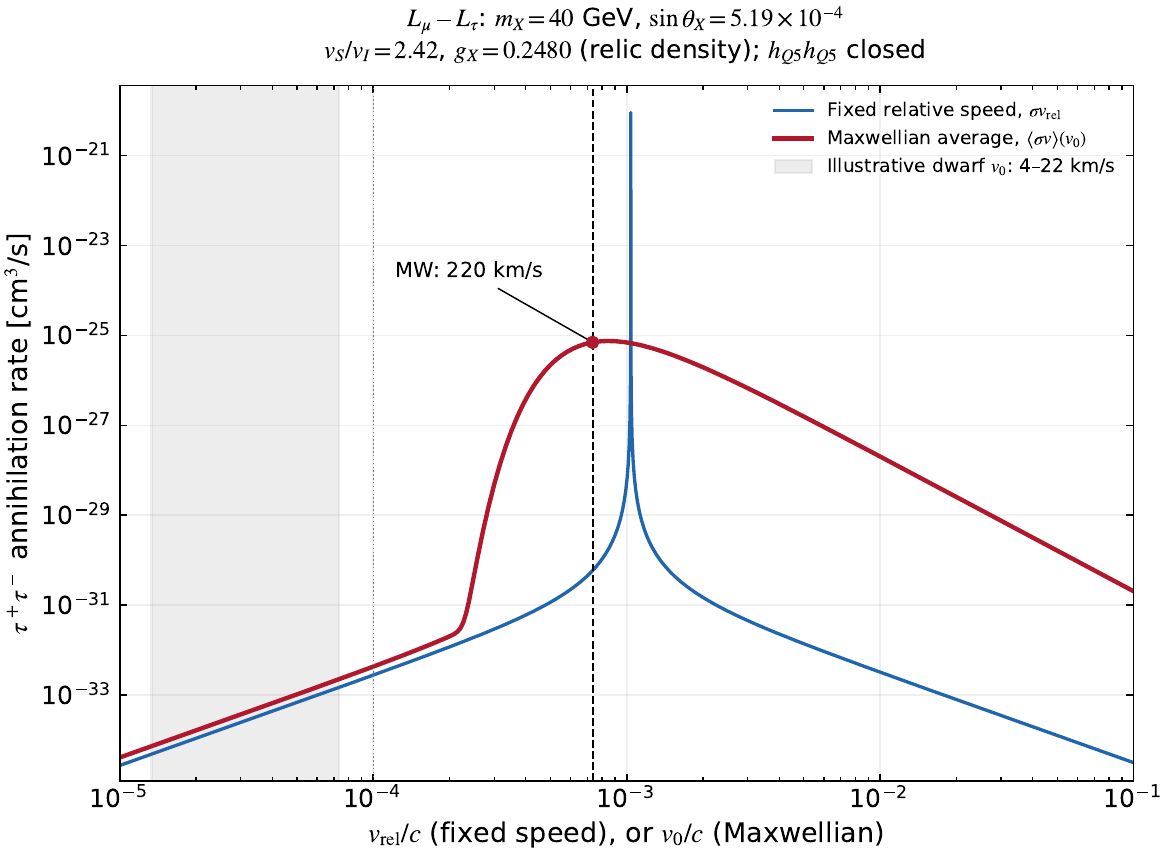}
 \end{center}
\caption{Averaged velocity-dependent cross sections for the DM annihilations into $WW$ in Model I (left) and into $\tau{\bar\tau}$ in Model III (right), both in red lines. The blue lines correspond to the DM annihilation cross section before average and the dashed line corresponds to $v_0=220\,{\rm km/s}$ in MW. The gray region is where the bounds from Fermi-LAT dwarf galaxies appear. }
\label{fig:velocity-dep}
\end{figure}

In Fig.~\ref{fig:velocity-dep}, we depict the averaged cross sections for the DM annihilations into $WW$ and $\tau{\bar\tau}$ in Model I and Model III, respectively, by choosing the benchmark scenarios with a small mixing.  The DM annihilation cross sections are near the maximum values on-resonance in MW, taking $\langle\sigma v\rangle_{WW}=5.66\times 10^{-25}{\rm cm^3/s}$ for $m_X=400\,{\rm GeV}$ and $\langle\sigma v\rangle_{\tau{\bar\tau}}=7.02\times 10^{-26}{\rm cm^3/s}$ for $m_X=40\,{\rm GeV}$.
On the other hand, the same DM annihilation cross sections are suppressed at smaller velocities, avoiding the strong bounds from the Fermi-LAT gamma-ray searches with dwarf galaxies  \cite{dwarf}.

\subsection{Model II: The case with $U(1)_{B-L}$}

\subsubsection{Direct detection for dark matter}

In Model II with $U(1)_{B-L}$, the DM-nucleon scattering is nonzero at the tree level, so 
the effective DM-nucleon scattering cross section is given by
\bea
\sigma^{\rm SI}_{{\rm DM}-N}=\frac{1}{2}(\sigma^{\rm SI}_{X_+N} +\sigma^{\rm SI}_{X_-N} ), \quad N=p,n
\eea
where
\bea
\sigma^{\rm SI}_{X_\pm-N} = \frac{\mu^2_N}{4\pi}\, g^2_{Z'} g^2_X \sin^2(2\theta_{X'}) \bigg|\frac{1}{m^2_{{\tilde Z}'}}-\frac{1}{m^2_{{\tilde X}_3}} \bigg|^2, \quad N=p,n.
\eea
In this case, the DM-nucleon scattering cross section is the same for both neutron and proton, so we can impose the direct detection bounds on $\sigma_N=\sigma^{\rm SI}_{{\rm DM}-N} $.

\begin{figure}[!t]
\begin{center}
 \includegraphics[width=0.40\textwidth,clip]{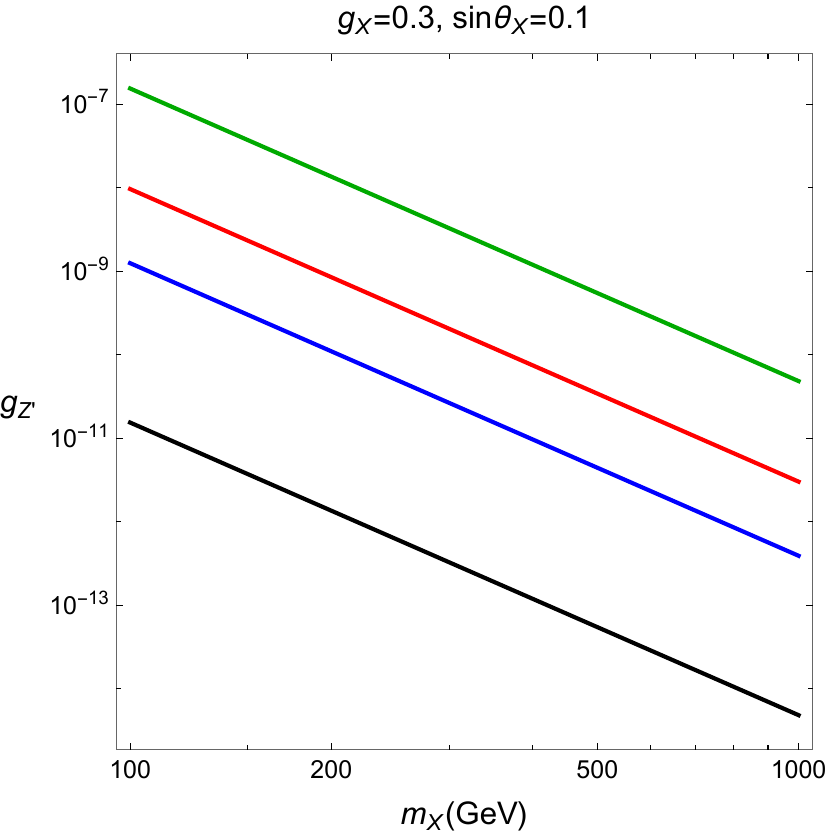} \,\,\,\,
  \includegraphics[width=0.40\textwidth,clip]{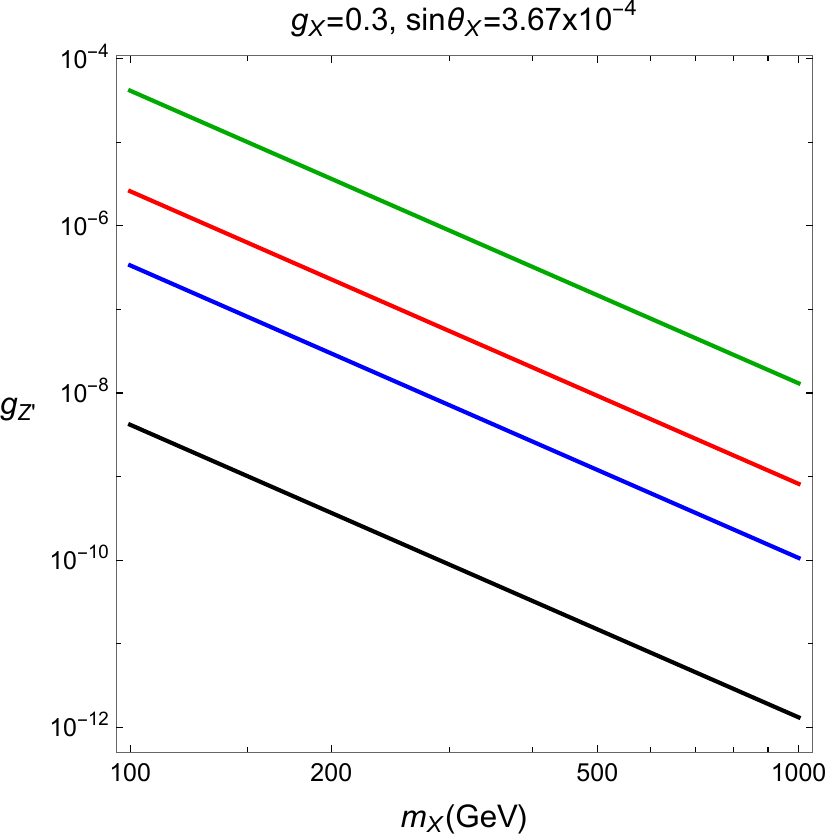} 
 \end{center}
\caption{(Left) Upper bounds on $g_{Z'}$ from direct detection at LZ as a function of the DM mass in Model II (with $U(1)_{B-L}$). We chose $m_{{\tilde Z}'}=100, 300, 500, 1000\,{\rm GeV}$ in black, blue, red and green lines, respectively, and took  $g_X=0.3$ and $\sin\theta_X=0.1$.   (Right) The same as the left plot, except  $\sin\theta_X=3.67\times 10^{-4}$. }
\label{fig:dd2}
\end{figure}

For comparison to the case with the dark $U(1)_{Z'}$, we show the LZ direct detection bounds on the gauge coupling $g_{Z'}$ for $U(1)_{B-L}$ as a function of the DM mass in Fig.~\ref{fig:dd2}.  Covering the case with a relatively heavy ${\tilde Z'}$ with $m_{{\tilde Z}'}\gtrsim 2m_X$, we took  $m_{{\tilde Z}'}=100, 300, 500, 1000\,{\rm GeV}$ in black, blue, red and green lines, respectively, and $g_X=0.3$ in both plots, and $\sin\theta_X=0.1 (3.67\times 10^{-4})$ in the left(right) plot of Fig.~\ref{fig:dd2}. Therefore, we find that $g_{Z'}$ is strongly constrained by the direct detection, so the DM annihilation channels into the SM particles through $U(1)_{B-L}$ are disfavored.

\subsubsection{Indirect detection and halo excess}

For $U(1)_{B-L}$,  the resonant DM annihilation channel, $X_+ X_-\rightarrow  f{\bar f}$, with $f$ being all the quarks and leptons in the SM, are $p$-wave suppressed, but they can be enhanced near the resonance in MW.  
So, it would be possible to explain the halo excess from the $X_+X_-\to b{\bar b}$ channel for $m_X=0.4-0.8\,{\rm TeV}$  and $\langle\sigma v\rangle_{b{\bar b}}=(5-9)\times 10^{-25}\,{\rm cm^3/s}$ \cite{haloexcess}.
However, the rest of the resonant channels, in particular, the DM annihilations into light quarks/charged leptons or $X_+X_-\to t{\bar t}$ also appear,  resulting in a combination of the steeper fall-off due to light quarks or charged leptons and a smoother spectrum due to top quarks. So, we would need a dedicated analysis of the full gamma-ray spectrum in this case. 

As the decay branching fraction of ${\tilde Z}'$ into leptons for  $U(1)_{B-L}$ is sizable, there is a strong dilepton bound on $U(1)_{B-L}$ at the LHC, limiting the ${\tilde Z}'$ mass to be above about $5\,{\rm TeV}$  for the SM-like gauge coupling \cite{dilepton}. For a small $g_{Z'}$,  it  is still possible to take $m_{{\tilde Z}'}<m_{{\tilde X}_3}\simeq 2m_X=0.8-1.6\,{\rm TeV}$  for the resonant condition. However, the DM annihilation channels into the SM particles through $U(1)_{B-L}$ are strongly suppressed due to the strong bounds on $g_{Z'}$, required by the direct detection bounds in the previous subsection. Although the correct relic density can be obtained from the freeze-out with $h_{Q_5} h_{Q_5}$ in the model, we don't pursue the Model II for the resonant enhancement.

\subsection{Model III: The case with $U(1)_{L_\mu-L_\tau}$}

\subsubsection{Direct detection for dark matter}

In Model III with $U(1)_{L_\mu-L_\tau}$, there is no elastic DM-nucleon scattering at the tree level in the absence of a gauge kinetic mixing, so the direct detection bounds are weak due to loop corrections.  So, the DM-nucleon scattering is not relevant for the current discussion on WIMP-like dark matter. In the presence of a gauge kinetic mixing for $U(1)_{L_\mu-L_\tau}$, the DM-nucleon scattering cross section is given as eq.~(\ref{DM-nucleon1}), so the direct detection bounds are the same as in the case for the dark $U(1)_{Z'}$.
Thus, we can constrain the gauge kinetic mixing by the direct detection, but not the gauge coupling $g_{Z'}$ for $U(1)_{L_\mu-L_\tau}$. 
As a result, there is a chance to enhance the $p$-wave annihilations into the SM particles through the $s$-channel resonances in this case, being consistent with the direct detection bounds.

\subsubsection{Indirect detection and halo excess}

For $U(1)_{L_\mu-L_\tau}$,  the resonant DM annihilation channel, $X_+ X_-\rightarrow  f{\bar f}$, are $p$-wave suppressed, but they can be enhanced near the resonance in MW,  so it would be still possible to explain the halo excess from the $X_+X_-\to \tau^+ \tau^-$ channel for $m_X=40-80\,{\rm GeV}$  and $\langle\sigma v\rangle_{\tau^+\tau^-}=(7-9)\times 10^{-26}\,{\rm cm^3/s}$ \cite{haloexcess}.
As the current collider bounds on a light ${\tilde Z}'$ are not strong for a small gauge kinetic mixing \cite{trident,lightZp}, we could take $m_{{\tilde Z}}< m_{{\tilde X}_3}\simeq 2m_X=80-160\,{\rm GeV}$ for the resonant condition on ${\tilde X}_3$.

We remark that the rest of the resonant channels, $X_+X_-\to \mu{\bar\mu}, \nu_\mu {\bar \nu}_\mu, \nu_\tau {\bar \nu}_\tau$, with the same branching ratios as the one for  $X_+X_-\to \tau^+ \tau^-$, would be equally enhanced by the same resonance in MW and contribute a steeper fall-off due to $\mu{\bar\mu}$ to the gamma-ray spectra coming from the DM annihilations. So, in this case, we need to check the consistency of the extra annihilation channels with the halo excess in more detail, which will be postponed in the future work.

\begin{figure}[!t]
\begin{center}
 \includegraphics[width=0.40\textwidth,clip]{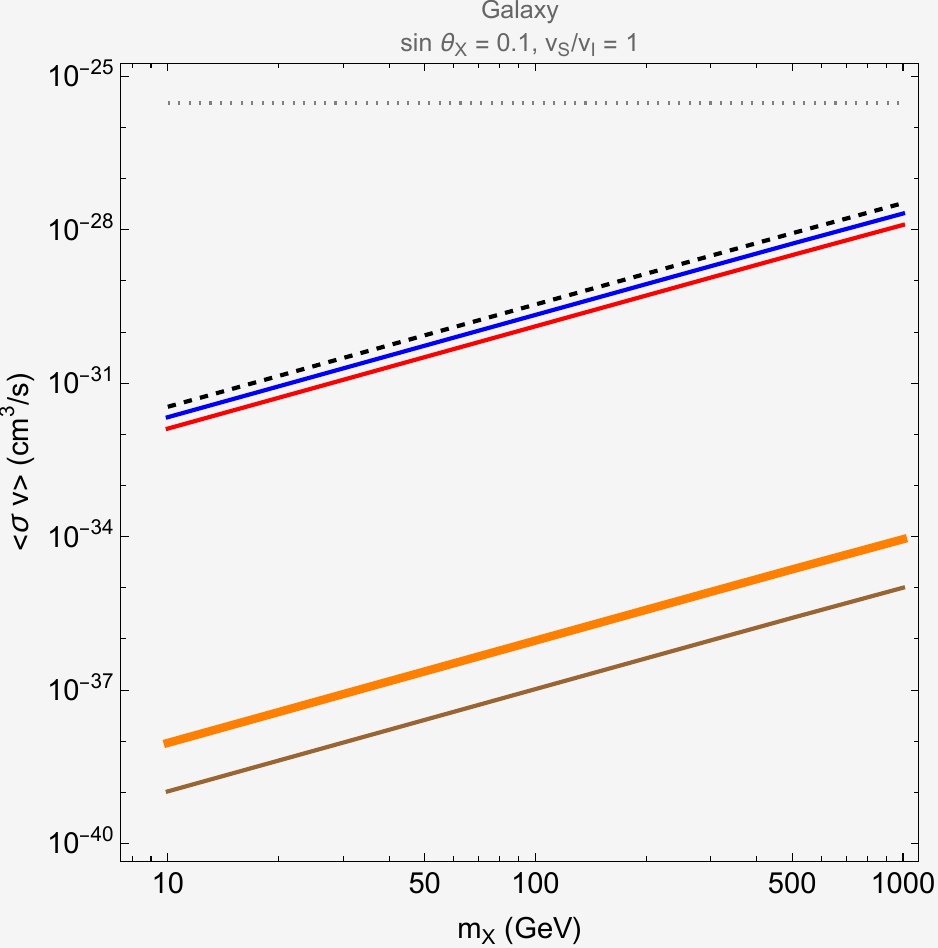} \,\,\,\,
  \includegraphics[width=0.40\textwidth,clip]{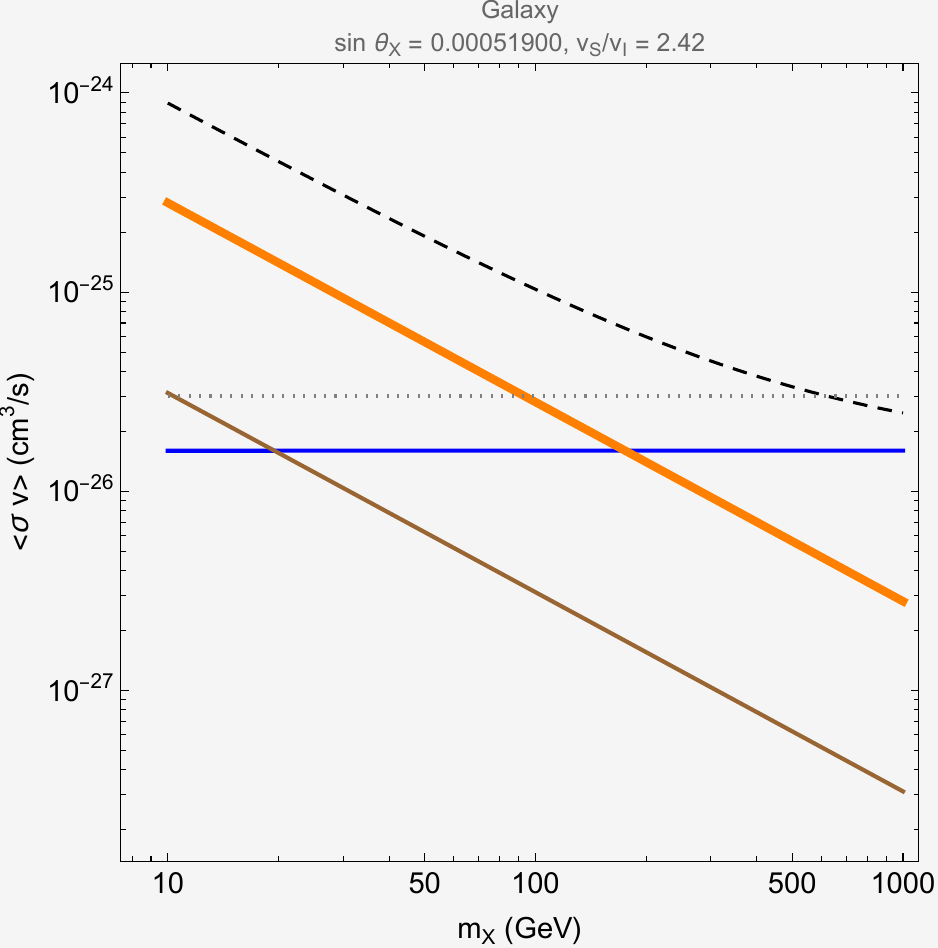}
 \end{center}
\caption{Model III (with $U(1)_{L_\mu-L_\tau}$): averaged annihilation cross sections for dark matter in MW for two benchmark points, being consistent with the correct relic density. DM annihilation cross sections for $X_+X_-\to (\mu{\bar\mu}, \tau{\bar\tau}, \nu_\mu{\bar\nu}_\mu+\nu_\tau{\bar\nu}_\tau)$, $h_{Q_5}h_{Q_5}$, ${\tilde Z}'s$, ${\tilde Z}'{\tilde Z}'$, are shown in orange, red, brown and blue lines, respectively. We took $g_X=0.248, m_{h_{Q_5}}=0.3 m_X$ on left, $g_X=0.053, m_{h_{Q_5}}=1.5m_X$ on right, and $m_s=0.5 m_X$ for both plots. The dashed line corresponds to the total cross section and the dotted line is the typical thermal cross section, $3\times 10^{-26}\,{\rm cm^3/s}$. }
\label{fig:galaxy-ann2}
\end{figure}

In Fig.~\ref{fig:galaxy-ann2}, we show the averaged annihilation cross sections for dark matter in MW for two benchmark models in Model III, satisfying the correct relic density and the direct detection bounds. As in Fig.~\ref{fig:ann2}, we took $\sin\theta_X=0.1(5.19\times 10^{-4})$ and $v_S/v_I=1(2.42)$ in the left(right) plot of Fig.~\ref{fig:galaxy-ann2}. 

First, for the large mixing scenario, as compared to the left plot of  Fig.~\ref{fig:ann2}, we find that the ordering of the $s$-wave and $p$-wave annihilation cross sections are reversed in the left plot of Fig.~\ref{fig:galaxy-ann2}, as the $s$-channels being off-resonance in MW, so the $s$-wave channels, ${\tilde Z}'{\tilde Z}'$ and $h_{Q_5}h_{Q_5}$, are dominant in MW. 
In this case, the ${\tilde Z}'$ gauge coupling is $g_{Z'}=0.0249$ and the ${\tilde Z}'$ mass varies by $m_{{\tilde Z}'}=10.1-101\,{\rm GeV}$ for $m_X=100-1000\,{\rm GeV}$, whereas $v_S$ varies by $v_S=403-4030\,{\rm GeV}$.
Thus,  as the  bounds from neutrino trident production  set $v_S>554\,{\rm GeV}$ at $2\sigma$ level \cite{trident}, the parameter space for $m_X<554\,{\rm GeV}$ is in tension.

On the other hand, for the small mixing scenario, as compared to the right plot of  Fig.~\ref{fig:ann2}, the $p$-wave leptonic channels, $(\mu{\bar\mu}, \tau{\bar\tau}, \nu_\mu{\bar\nu}_\mu+\nu_\tau{\bar\nu}_\tau)$, and the $Z's$ channel, shown in orange and brown lines, become dominant in MW,  in the right plot of Fig.~\ref{fig:galaxy-ann2}, and the leptonic channels can exceed the thermal cross section by the order of magnitude.
Therefore, in Model III, we can explain the halo excess through the $\tau{\bar \tau}$ channel by the $s$-channel resonance in the small mixing scenario. 
In this case, the ${\tilde Z}'$ gauge coupling is $g_{Z'}=1.29\times 10^{-4}$ and  the ${\tilde Z}'$ mass varies by $m_{{\tilde Z}'}=0.126-1.26\,{\rm GeV}$ for $m_X=100-1000\,{\rm GeV}$, whereas $v_S$ varies by $v_S=976-9760\,{\rm GeV}$ satisfying the bounds from neutrino trident production in the entire parameter space of the plot.

\section{Conclusions}

We presented the $SU(2)_X\times U(1)_{Z'}$ models for vector dark matter where $U(1)_{Z'}$ can be taken as anomaly-free gauge symmetries beyond the SM.  We showed that the $s$-channel resonance condition for dark matter is obtained from the VEV of a quintuplet Higgs scalar of $SU(2)_X$, remaining valid approximately in the presence of a small dark Weinberg angle between two dark isospin-neutral gauge bosons. Although the DM annihilation channels into the visible sector are suppressed by the combination of the $p$-wave suppression and a small dark Weinberg angle, they can be enhanced by the efficient resonances in MW, exceeding the thermal cross section by the order of magnitude. 

We showed that the $U(1)_{B-L}$ case is subject to strong bounds from direct detection and relic density for dark matter, so it is limited for the resonantly-enhanced DM annihilations in MW. Thus, focusing on dark $U(1)_{Z'}$  or $U(1)_{L_\mu-L_\tau}$ models, we found that the $p$-wave DM annihilations into $WW$  in the dark $U(1)_{Z'}$ case or $\tau{\bar\tau}$ in the $U(1)_{L_\mu-L_\tau}$ model can be enhanced on-resonance  to account for the gamma-ray excesses observed in the MW halo while satisfying the bounds from Fermi-LAT dwarf galaxies. It would be worthwhile to study the detailed DM phenomenology in cosmic gamma-ray or neutrino searches by including the other annihilation channels which are also enhanced on-resonance in MW, such as $f{\bar f}$ with $f$ being the charged fermions in the SM in the dark $U(1)_{Z'}$ case, and $\mu{\bar\mu}, \nu_\mu{\bar\nu}_\mu, \nu_\tau{\bar\nu}_\tau$ in the $U(1)_{L_\mu-L_\tau}$ model.

\section*{Acknowledgments}

The work is supported in part by Basic Science Research Program through the National
Research Foundation of Korea (NRF) funded by the Ministry of Education, Science and
Technology (NRF-2022R1A2C2003567). 
This research was supported by the Chung-Ang University Graduate Research Scholarship in 2025.
We used ChatGPT-6.2 Sol Medium for drawing some of the plots in the paper, but the authors have the full responsibility for writing the paper, deriving all the formulas in the paper and making the detailed discussions throughout the paper.

\def\theequation{A.\arabic{equation}}

\setcounter{equation}{0}

\vskip0.8cm
\noindent
{\Large \bf Appendix A: Double dark photon portals}

We discuss the mixings and gauge interactions of neutral gauge bosons in the presence of a gauge kinetic mixing for the dark $U(1)_{Z'}$.
We can generalize the discussion easily to the cases for $U(1)_{B-L}$ and $U(1)_{L_\mu-L_\tau}$ by adding their direct gauge interactions to the SM.  

 In the interaction basis, $(B_\mu, W_{3\mu},Z'_\mu,X_{3\mu})$, the dark gauge bosons can be written in terms of approximate mass eigenstates $({\tilde A}_\mu,{\tilde Z}_\mu, {\tilde Z}'_\mu,{\tilde X}_{3\mu})$ \cite{VDM}, as follows,
\begin{equation}
\left(
\begin{array}{c}
 B_\mu \\
 W_{3\mu} \\
 Z'_\mu \\
 X_{3\mu} \\
\end{array}
\right)=O_W O_X \left(
\begin{array}{c}
 \tilde{A}_\mu \\
 \tilde{Z}_\mu \\
 \tilde{Z}'_\mu \\
 \tilde{X}_{3\mu} \\
\end{array}
\right) \label{gaugerot}
\end{equation}
with
\bea
O_W&=&\left(
\begin{array}{cccc}
 c_W & t_{\xi } s_{\zeta }-s_W c_{\zeta } & -s_W s_{\zeta }-t_{\xi } c_{\zeta } & 0 \\
 s_W & c_W c_{\zeta } & c_W s_{\zeta } & 0 \\
 0 & -s_{\zeta }/c_{\xi } & c_{\zeta }/c_{\xi } & 0 \\
 0 & 0 & 0 & 1 \\
\end{array}
\right), \\
O_X&=& \left(
\begin{array}{cccc}
 1 & 0 & 0 & 0 \\
 0 & 1 & 0 & 0 \\
 0 & 0 & c_{\theta _X'} & -s_{\theta _X'} \\
 0 & 0 & s_{\theta _X'} & c_{\theta _X'} \\
\end{array}
\right).
\eea
Here, $c_\xi\equiv \cos\xi$, $t_\xi\equiv \tan\xi$,  $c_W\equiv \cos\theta_W$,  $s_W\equiv \sin\theta_W$, and $\zeta$ is the approximate mixing angle between $Z'$ and $Z$ bosons, given by
\bea
\tan(2\zeta)=\frac{m^2_Z s_W \sin(2\xi)}{m^2_{Z'}-m^2_Z (c^2_{\xi}-s^2_W s^2_\xi)}.
\eea
In the limit of $m^2_{Z'}\ll m^2_Z$ and $|\xi|\ll 1$, we obtain $\zeta\approx -s_W \xi$. 
Moreover, we get the approximate mass eigenvalues for $Z$-like and $Z'$-like gauge bosons as
\bea
m^2_{1,2}=\frac{1}{2} \left[ m^2_Z (1+s^2_W t^2_\xi)+ m^2_{Z'}/c^2_\xi\pm \sqrt{\Big(m^2_Z(1+s^2_W t^2_\xi)+m^2_{Z'}/c^2_\xi\Big)^2-4m^2_Z m^2_{Z'}/c^2_\xi}\right].
\eea

From the current interactions in the interaction basis,
\bea
{\cal L}_{\rm EM/NC}&=&g_X X_{3\mu} J^\mu_{X_3} + g_{Z'} Z'_\mu J^\mu_{Z'} \nonumber \\ 
&&+e(s_W W_{3\mu}+c_W B_\mu) J^\mu_{\rm EM} +\frac{e}{2s_W c_W}\,(c_W W_{3\mu}- s_W B_\mu )J^\mu_Z
\eea
where $J_{X_3}^\mu$ and $J_{Z^\prime}^\mu$ are dark-neutral and $Z'$ currents, and $ J^\mu_{\rm EM} $ and $J^\mu_Z$ are electromagnetic and neutral currents, using eq.~(\ref{gaugerot}), we can rewrite the above current interactions in the basis of mass eigenstates, at the linear order in $\varepsilon\equiv c_W t_\xi\approx c_W\xi$ and at the zeroth order in $m^2_{Z'}/m^2_Z$, as
 \bea
{\cal L}_{\rm EM/NC}&=& e \tilde{A}_\mu J^\mu_{\rm EM} + \tilde{Z}_\mu  \bigg[ \frac{e}{2s_Wc_W} J^\mu_Z + \varepsilon g_{Z^\prime} t_W  J^\mu_{Z^\prime} \bigg] \nonumber \\
&& +\tilde{Z}^\prime_\mu \bigg[ g_X \sin (\theta_X') J_{X_3}^\mu +g_{Z^\prime} \cos (\theta_X') J_{Z^\prime}^\mu -e \varepsilon \cos (\theta_X') J_\text{EM}^\mu   \bigg] \\
&& +\tilde{X}_{3 \mu} \bigg[ g_X \cos (\theta_X') J_{X_3}^\mu -g_{Z^\prime} \sin (\theta_X') J_{Z^\prime}^\mu +e \varepsilon \sin (\theta_X') J_\text{EM}^\mu   \bigg]. \nonumber
\label{eq:IntCurrentsNVDM}
\eea
Therefore, the resulting gauge interactions are of double dark portal type through $\tilde{Z}^\prime$ and $\tilde{X}_3$, both of which couple to the electromagnetic currents. 

We note that there are also suppressed interactions between the SM Higgs $h$, ${\tilde Z}$ boson and ${\tilde X}_3/{\tilde Z}'$ at the linear order in $m^2_{Z'}/m^2_Z$, as
\bea
{\cal L}_{\rm Higgs}= \frac{2m^2_{Z'}}{v} \varepsilon\sin(\theta'_X)t_W h {\tilde Z}_\mu {\tilde X}^\mu_3- \frac{2m^2_{Z'}}{v} \varepsilon\cos(\theta'_X)t_W h {\tilde Z}_\mu {\tilde Z}^{\prime\mu}.
\eea
Thus, if $h\to {\tilde Z} {\tilde Z}'$ is allowed, there is a constraint on the $h-{\tilde Z}-{\tilde Z}^\prime$ interaction from the non-standard decays of the Higgs boson.
On the other hand, the $h-{\tilde Z}'-{\tilde X}_3$ interaction is suppressed by the factor of $\varepsilon (m_{Z'}/m_Z)^2$ as compared to the above interactions.

\def\theequation{B.\arabic{equation}}

\setcounter{equation}{0}

\vskip0.8cm
\noindent
{\Large \bf Appendix B: Dark Higgs interactions}

We show the details of the dark gauge interactions for the quintuplet Higgs, which is relevant for the resonant mass condition for the $SU(2)_X$ gauge bosons.

From the generators for $SU(2)_X$, $t_i(i=1,2,3)$, we define the ladder operators by $t_\pm =\frac{1}{2}(t_1\pm i t_2)$.
Then,  in the basis of $|I,I_3\rangle$, which are the eigenstates of dark isospin operators, $I^2=t^2_i$ and $I_3=t_3$,  with eigenvalues, $I(I+1)$ and $I_3$, respectively, we obtain the matrix elements for $t_\pm$ as
\bea
\langle I, I'_3|t_\pm |I,I_3\rangle=\frac{1}{2}\sqrt{(I\mp I_3)(I\pm I_3+1)}\, \delta_{I'_3,I_3\pm 1}.
\eea
For instance, for the quintuplet Higgs $Q_5$, the generators of $SU(2)_X$ take the following forms,
\bea
t_+=\left( \begin{array}{ccccc}   0 & 1 & 0 & 0 & 0 \\ 0 & 0 & \sqrt{\frac{3}{2}} & 0 & 0 \\ 0 & 0 & 0 & \sqrt{\frac{3}{2}} & 0  \\  0 & 0 & 0 & 0 & 1 \\ 0 & 0 & 0 & 0 & 0 \end{array}\right), \quad t_3=\left( \begin{array}{ccccc}   2 & 0 & 0 & 0 & 0 \\ 0 & 1 & 0 & 0 & 0 \\ 0 & 0 & 0 & 0 & 0  \\  0 & 0 & 0 & -1 & 0 \\ 0 & 0 & 0 & 0 & -2 \end{array}\right),
\eea
and $t_-=t^\dagger_+$.
Then, from the covariant derivative for the quintuplet Higgs,
\bea
D_\mu Q_5=\bigg( \partial_\mu -i\sqrt{2}g_X (t_+ X^\dagger_\mu + t_- X_\mu)-ig_X t_3 X_{3\mu}- i q_{Q_5}g_{Z'} Z'_\mu \bigg) Q_5,
\eea
with $q_{Q_5}=I=2$,
we obtain it in the components of the column vector by
\bea
(D_\mu Q_5)_1 &=&\partial_\mu h^{(4)}-i\sqrt{2}g_X X^\dagger_\mu h^{(3)}-2i (g_X X_{3\mu}+g_{Z'}Z'_\mu) h^{(4)}, \\
(D_\mu Q_5)_2 &=&\partial_\mu h^{(3)} -i\sqrt{2} g_X \Big(X_\mu h^{(4)}+\sqrt{\frac{3}{2}} X^\dagger_\mu h^{(2)} \Big)-i (g_X X_{3\mu} +2 g_{Z'} Z'_\mu )h^{(3)}, \\
(D_\mu Q_5)_3 &=&\partial_\mu h^{(2)}-i\sqrt{3} g_X X_\mu h^{(3)}-2ig_{Z'} Z'_\mu h^{(2)}, \\
(D_\mu Q_5)_4 &=&-i\sqrt{2}g_X \bigg(\sqrt{\frac{3}{2}} X_\mu h^{(2)} +\frac{1}{\sqrt{2}}(v_{Q_5}+h_{Q_5}) X^\dagger_\mu\bigg), \\
(D_\mu Q_5)_5 &=& \frac{1}{\sqrt{2}}\partial_\mu h_{Q_5}+\sqrt{2}i  (v_{Q_5}+h_{Q_5})( g_X X_{3\mu}-g_{Z'} Z'_\mu).
\eea
Then, we obtain the dark gauge interactions for the quintuplet Higgs in components as in the text. 

Moreover,  the self-interactions for dark Higgs contain $(Q^\dagger_5 t_i Q_5)(Q^\dagger_5 t_i Q_5)$, with
\bea
Q^\dagger_5 t_1 Q_5&=& h^{(4)*} h^{(3)} + h^{(3)*} h^{(4)} +\sqrt{\frac{3}{2}} \Big(h^{(3)*} h^{(2)}+ h^{(2)*}h^{(3)}\Big), \\
Q^\dagger_5 t_2 Q_5&=& -i\bigg(h^{(4)*} h^{(3)} - h^{(3)*} h^{(4)} +\sqrt{\frac{3}{2}} \Big(h^{(3)*} h^{(2)}- h^{(2)*}h^{(3)}\Big)\bigg), \\
Q^\dagger_5 t_3 Q_5 &=& 2|h^{(4)}|^2+|h^{(3)}|^2- (v_{Q_5}+ h_{Q_5})^2.
\eea
Then, the extra quartic couplings for the quintuplet Higgs are given by ${\tilde\lambda}_{H_X}(Q^\dagger_5 t_i Q_5)^2$. They are given explicitly as follows,
\bea
(Q^\dagger_5 t_i Q_5)^2 &=& 8 |h^{(4)}|^2 |h^{(3)}|^2 + 6 |h^{(3)}|^2 |h^{(2)}|^2 + 4 |h^{(4)}|^4 + |h^{(3)}|^4 + (v_{Q_5}+h_{Q_5})^4\nonumber \\
&+&\Big(\sqrt{6} h^{(4)*} h^{(2)*}(h^{(3)})^2 +{\rm h.c.} \Big) -2(2|h^{(4)}|^2+ |h^{(3)}|^2) (v_{Q_5}+h_{Q_5})^2.
\eea

\end{document}